\documentclass[sn-basic,Numbered]{sn-jnl}
\usepackage{float}
\usepackage{graphicx}
\usepackage{amsmath}
\usepackage{amssymb}
\usepackage{amsthm}

\newcommand{\Rbar}{\ifmmode{I\hskip -3pt R} \else{\hbox{$I\hskip -3pt R$}}\fi}

\newsavebox{\zzzbar}
\sbox{\zzzbar}
  {{\mbox{
  \setlength{\unitlength}{0.9em}
  \begin{picture}(0.6,0.7)(0.4,0) 
  \thicklines
  \put(0,0){\line(1,0){0.6}} 
  \put(0,0.75){\line(1,0){0.575}} 
  \multiput(0,0)(0.0125,0.025){30}{\rule{0.3pt}{0.3pt}} 
  \multiput(0.2,0)(0.0125,0.025){30}{\rule{0.3pt}{0.3pt}} 
  \put(0,0.75){\line(0,-1){0.15}} 
  \put(0.015,0.75){\line(0,-1){0.1}} 
  \put(0.03,0.75){\line(0,-1){0.075}} 
  \put(0.045,0.75){\line(0,-1){0.05}} 
  \put(0.05,0.75){\line(0,-1){0.025}} 
  \put(0.6,0){\line(0,1){0.15}} 
  \put(0.585,0){\line(0,1){0.1}} 
  \put(0.57,0){\line(0,1){0.075}} 
  \put(0.555,0){\line(0,1){0.05}} 
  \put(0.55,0){\line(0,1){0.025}} 
  \end{picture}}}}

\newsavebox{\uuunit}                   

\sbox{\uuunit}
    {{\mbox{\setlength{\unitlength}{0.825em}
     \begin{picture}(0.6,0.7) 
        \thicklines
        \put(0,0){\line(1,0){0.5}} 
        \put(0.15,0){\line(0,1){0.7}} 
        \put(0.35,0){\line(0,1){0.8}}
       \multiput(0.3,0.8)(-0.04,-0.02){12}{\rule{0.5pt}{0.5pt}} 
     \end {picture}}}}

\newcommand{\rectangle}[3]{\vcenter {\hrule height#3 \mbox
{\vrule width#3 height#2 \kern#1 \vrule width#3}\hrule height#3}}

\newtheorem{theorem}{Theorem}[section]
\newtheorem{lemma}{Lemma}[section]
\newtheorem{corollary}{Corollary}
\newtheorem{proposition}{Proposition}[section]

\usepackage{color}

\begin{document}

\title[An exact analytic solution for the 3D target problem of a 2M-GLS]{An exact analytic solution for the 3D target problem of a two-mirror laser scanner}

\author*[1]{\fnm{Rudi} \sur{Penne}}\email{rudi.penne@uantwerpen.be}

\author[1]{\fnm{Ivan} \sur{De Boi}}\email{ivan.deboi@uantwerpen.be}

\author[1]{\fnm{Steve} \sur{Vanlanduit}}\email{steve.vanlanduit@uantwerpen.be}

\affil*[1]{\orgdiv{InViLab}, 
\orgname{Faculty of Applied Engineering, University of Antwerp}, \orgaddress{\street{Groenenborgerlaan 171}, \city{Antwerpen}, \postcode{2020}, \country{Belgium}}}

\abstract{We investigate the 3D target problem for a two-mirror galvanometric laser
scanner (2M-GLS), where the target is a given spatial point and where we aim to find a
pair of mirror angles that deflect the laser such that it hits the target.\\ 
We assume no
knowledge about the specific geometry of the 2M-GLS, but we assume that we can measure the outgoing lasers. 

Our main contribution is an exact analytic solution of the
target problem from a minimal given set of five outgoing lasers, assuming that three of
them are generated by the same first mirror angle, and that three of them share the
same second mirror angle. Our solution requires solving a quartic equation, which can
be analytically solved in a closed form. 

In addition, we extend our minimal solution to a
practical and robust algorithm, which is validated by synthetic and real experiments.}

\keywords{2M-GLS, 3D target problem, Pl\"ucker coordinates, line congruence, exact analytic solution.}
\maketitle
\section*{Funding}
\noindent Ivan De Boi is funded by the FWO postdoc fellowship 1217125N.

\section{Introduction}

A two-mirror galvanometric laser scanner (2M-GLS) is a device with two mirrors, both of which are able to rotate around an individual steady axis. In addition,
a 2M-GLS contains a fixed incoming laser, which is deflected by both
mirrors that are rotated according to an angle pair $(\alpha,\beta)$ controlled by the user. The result is an outgoing laser in some required direction (Figure~\ref{fig_vibro}).
This type of laser scanner is fast and has a reliable repeatability, making it useful in applications such as laser vibrometry, surface inspection, active 3D sensing, automated fiber placement,
etc\ldots
\cite{Posgalvano,twomir1,twomir2,twomir3,AFP}. \\
The main contribution of this paper is to provide an exact analytic solution for the {\em 3D target problem} or {\em reverse calibration} of a 2M-GLS. More precisely, from a data set of 5 outgoing lasers, our solver computes for a given 3D-point (target) the appropriate mirror angles $(\alpha,\beta)$ that generate an outgoing laser that hits the query point. 
We assume no knowledge about the specific geometry of the 2M-GLS (no calibration), but we assume that we can measure the outgoing lasers and
obtaining their Pl\"ucker coordinates in the same reference frame that locates the target. 

Each forward 3D-calibration 
of a 2M-GLS aims to offer a computation tool that predicts the resulting laser for any input angle pair.
Such calibrations always assume a model of the physical device, which can vary from mathematically transparent to a ML black box.
This article does not address this forward calibration, but in an analogous manner, solving the target problem is framed by the choice of the model representation.

We propose a 3D target solution for a 2M-GLS that is modeled by a line-congruence model, introduced in \cite{lasercalc}. There the authors explain, representing lasers and mirrors by perfect Euclidean lines and planes, that the outgoing lasers are the lines of a (nonlinear) congruence \cite{PW,PoPeRa,PoStu,LineCongr}, the so-called {\em 2M-congruence}. This line variety consists of a nested family of coaxial 
one-sheeted hyperboloids of revolution. 
Based on this 2M-congruence model, the calibration method of \cite{lasercalc} bypasses the physical device parameters and computes the outgoing laser
for any given angle pair $(\alpha,\beta)$ simply as
a linear combination of a selection of measured lasers. 
Because our algorithms and arguments are supported by this congruence model, we briefly recall the fundamentals in Section~\ref{sec_2MGLS} (Theorem~\ref{th_gridcalib}). 

The coefficients
of the linear combination that generates the laser for a given
mirror angle pair $(\alpha,\beta)$ are determined by the affine circle coefficients introduced in \cite{lasercalc}. 
For the convenience of the reader, these circle relations are recalled in
Section~\ref{sec_affcirc}, where we also present a new version of Theorem 3 of \cite{lasercalc} (Theorem~\ref{th_lines}), applying the
affine combinations for all ruled surfaces of revolution (proven
in Appendix~\ref{sec_circlin}).\\
Another new contribution in this context is the introduction of
{\em weighted circle relations}, a projective-geometry version
of the circle relations of \cite{lasercalc} (Section~\ref{sec_weightedpoints}). Their applications will be elaborated in future work, but in this article they serve as important ingredient in the
proof of Theorem~\ref{th_target}, the corner stone of our solution for the 3D target problem (Section~\ref{sec_3Dtarget}).

The main contribution of this work is the proof of the (to our knowledge) first exact analytic solution for the 3D target problem from a given set of outgoing lasers (Theorem~\ref{th_main}). More precisely,
we assume that we are given (the Pl\"ucker coordinates of) a minimal set of five outgoing lasers of a (non-calibrated) 2M-GLS, three of them generated by the same first mirror angle and three of
them sharing the same second mirror angle.
Our solution requires solving a quartic equation, which can be done by
an analytical formula. Each root of this quartic corresponds to a position of the first mirror ($\alpha$), which on its turn determines a proper position of the second mirror ($\beta$) such that the resulting laser deflection hits
the target. The side effect is that our
mathematical model might provide multiple (up to 4) solutions for the target problem. 
This is no shortcoming of our method, because from a mathematical point of view
the target point might belong to more than one line of the 2M-congruence, implying
more than one mathematical solution for the posed target problem (generically 4).
Of course, in practical applications, we surely disregard the non-real solutions, and also those angles that are out the rotation range of the physical device. 

In Section~\ref{sec_algo} we propose an algorithm based on the solution of Theorem~\ref{th_main} and on a polished version of the $3\times 3$ laser grid representation of a calibrated 2M-GLS (Theorem~\ref{th_gridcalib}). 
In Appendix~\ref{sec_exp} we show some results of experiments that implement the proposed algorithm. 
In Appendix~\ref{sec_synthexp} we investigate the sensitivity of the separate steps in the algorithm, comparing and deciding between the different choices that we can make.
Inspired by the observations in a simulated setup, we present the results of real experiments in Appendix~\ref{sec_realexp}.

The main objective of this article is the presentation
of an exact minimal analytical solution of the 3D target problem. But due to the linear calculus in the 2M-congruence model, our theoretical method can be extended to an accurate and robust algorithm. In a real experimental setting, the computed laser line misses the given 3D targets by an error varying from 2 to 5 mm. This is within the physical tolerance of the laser dot diameter and the spatial localization of the target.\\
The implemented algorithm spends almost all its running time in the preprocessing phase (Section~\ref{sec_algo}), yielding a real time performance for target queries, once the 3D location is known.

\section{Related Work}

Unlike conventional forward calibration, which aims to establish a mapping from mirror control angles to the corresponding outgoing laser rays, our work addresses the reverse 3D target problem: determining the mirror angles required for a laser ray to pass through a given spatial point. Although a forward calibration model can in principle be inverted numerically, this generally requires solving an additional optimization problem for each target. Instead, we exploit the geometric structure of the two-mirror line congruence to derive an exact analytical solution directly from a small set of measured outgoing laser lines, without identifying the intrinsic geometric parameters of the scanner or constructing a complete forward calibration model. The resulting quartic equation also reveals the possible multiplicity of solutions, an important geometric property that is not immediately apparent from conventional forward calibration approaches.

Since we believe that this work contains the first exact analytic solution of the 3D target problem for a 2M-GLS, we cannot refer to another similar result. Nevertheless we provide a section with related work.

First at all, it is interesting to mention some choices of GLS models that are suggested by other authors, mostly with the aim of calibration. Existing calibration methods for galvanometric laser scanners can roughly be
divided into physical model-based approaches, data-driven approaches, and
geometric ray-based approaches. 

Physical model-based methods estimate
parameters of the optical setup, such as mirror axes, mirror positions, and the
scanner geometry. For example, \cite{ModelGalvano} calibrate
a laser galvanometric scanning system by adapting a camera model, while \cite{modelGallaser,physical} propose a mathematical or physical model with
an associated
calibration procedure to determine the model parameters. Other works
investigate the optical behavior and accuracy of one- and two-mirror scanning
systems directly, including unified beam-deflection models for different
two-mirror architectures \cite{twomir2} and beam-spot position and
accuracy analysis \cite{twomir3}\\ 
All these methods are closely
related to laser steering, but they mainly address forward modeling or
calibration of the scanner geometry rather than the inverse 3D target problem considered here.

A second line of work avoids explicit physical modeling and instead learns the
relation between scanner inputs and measured outputs. In \cite{DDGalvano1} the authors proposed data-driven learning for calibrating
galvanometric laser scanners, and \cite{DDGalvano2} used
binocular stereo vision for effective data-driven calibration of a galvanometric
laser scanning system.\\
De Boi et al.\ introduced
Gaussian-process-based calibration methods for galvanometric setups, including
semi-data-driven calibration~\cite{IvanSemiDriven} and input/output
manifold-constrained Gaussian process regression~\cite{IvanConstrGP}. These
approaches are useful in practice because they can compensate for systematic
errors and imperfect hardware models. However, they generally provide an
interpolated or learned mapping between commanded angles and observed beam
positions or lines.\\ 
But all these previous works do not provide an analytic solution for
recovering the two mirror angles from an arbitrary 3D target point.

Recently, \cite{JeonLee} proposed an in-situ real-time targeting method for a 3D lidar-integrated galvanometric laser scanner. Their approach establishes a linear projective mapping from 3D target coordinates to galvanometer control parameters, similar to the calibration of pinhole cameras. Afterwards, the nonlinear errors are compensated by regression and neural-network models. In contrast, our method does not learn such an inverse mapping or require knowledge of the intrinsic scanner geometry, but derives the mirror angles analytically from measured outgoing laser lines using the geometric structure of the 2M-congruence.

The present work is most closely related to line-based sensor models and
algebraic descriptions of families of rays. In
\cite{raxel} the raxel imaging model and
ray-based calibration for non-pinhole cameras was introduced, while \cite{raygeo} surveyed ray geometry in non-pinhole camera systems. In
multi-view geometry, line congruences and algebraic line varieties have been
studied by \cite{PoStu}, and
related ideas appear in works on learning algebraic varieties from
samples~\cite{LearningAV}.\\ 
In order to calibrate a 2M-GLS, \cite{lasercalc} introduced the
2M-congruence model that implies the results in this article. But the contribution of the present paper goes beyond this
forward angular-control model by addressing the inverse 3D target problem. 

We tackle the fully spatial inverse targeting problem. In many ad-hoc applications the GLS only needs to operate on a fixed predetermined
work plane \cite{PlaneGalvano,review2DGLS}. Some commercial galvanometric laser scanners are sold with a preset calibration, modeling outgoing lasers by concentric cones, which is a simplified degeneration of the 2M-congruence model. The errors induced by this simplification can be corrected in case of a planar workspace by a post calibration, but are cumbersome in a 3D setting.

Finally, each learning method that is trained on the mapping from 3D targets to hitting mirror angle pairs will need significantly more training data than our method does. In addition, as we operate in the 2M-congruence model, for each hitting solution $(\alpha,\beta)$ we can immediately compute the corresponding (hitting) outgoing laser. This might be important for safety checks. We emphasize that our method provides multiple solutions, some of which might also be feasible for the GLS, offering alternative solutions if necessary. 

\section{The affine circle combination}
\label{sec_affcirc}

The core of the results in this paper is implied by a stable parametrized linear
combination of 3 points for generating the circumscribed circle. This linear combination (actually an affine combination) has been observed in
\cite{lasercalc}, but will be recalled in this section.

Let $A, B, C$ be three non-collinear points in an arbitrary Euclidean
dimension, and let ${\cal C}$ denote their circumscribing circle. Then each point $D$ in the generated plane can be expressed
as an affine combination of $A, B, C$.
If we restrict ourselves to points $D$ on the circumscribing circle ${\cal C}$ then the affine coefficients can be rational
parametrized, precisely formulated in Theorem~\ref{th_affcomb} (proven in
\cite{lasercalc}). 

\begin{theorem}
\label{th_affcomb}
Let $a=|BC|$, $b=|AC|$ and $c=|AB|$ denote the edge sizes of the triangle $ABC$, and let
$D=xA+yB+zC$ be a point on the circumscribing circle ${\cal C}$ of this triangle, with $x+y+z=1$.
If $M=AD\cap BC = tB + (1-t)C$ then
\begin{equation}
\label{eq_baryint}
(x\;\; y\;\; z) = \frac{(1\;\; t\;\; t^2)\cdot T}{(1\;\; t\;\; t^2)\cdot N},
\end{equation}
where
$$T=\left(
\begin{array}{ccc}
0&0&-b^2\\ a^2&-b^2&2b^2-c^2\\-a^2&b^2-c^2&c^2-b^2
\end{array}\right)\;\;\mbox{ and }\;\;
N=\left(
\begin{array}{c}
-b^2\\ a^2+b^2-c^2\\-a^2
\end{array}\right).
$$
\end{theorem}

It is important to make the following observations explicit:
\begin{itemize}
\item The entries of $T$ and $N$ are homogeneous (of degree 2), therefore, the coefficients of the rational functions $x=x(t), y=y(t), z=z(t)$ are scale independent, only depending on the relative angles
$\theta_{AB}, \theta_{AC}, \theta_{BC}$ between $A, B, C$, as viewed from
the center of the circle. 
\item From a computational point of view, it is useful to obtain the parameter $t$ (associated with the location of $M$ on $BC$) directly from
the circle points $A, B, C, D$, without computing $M$. Indeed:
\begin{equation}
    t= \frac{[ADC]}{[ABC]+[BDC]}
    \label{eq_t}
\end{equation}
where we use the brackets to denote oriented triangle areas. In a planar reference 
frame, these brackets
can be equally well computed as the determinants of the matrices with the standard homogeneous coordinates of the points as columns (yielding twice the oriented triangle areas).
\item If we choose the labeling of the points such that $A$ and $D$ interlace $B$ and $C$, then $M$ necessarily lies on the segment $]B,C[$, implying a stable parameter $t$ that belongs to $]0,1[$.
\end{itemize}

The remaining of this section explains how to lift the 
affine circle combination
from points to lines.
The direction and the orientation of a line $l$ in Euclidean 3-space can be represented by
a unit vector $r=(r_1,r_2,r_3)$ (with $||r||=1$). From a 
randomly selected reference point $p$ on $l$, we can compute
the moment $m=p\times r$ of $l$, which does not depend on the particular choice of $p$.
This yields the so-called (normalized) {\em Pl\"ucker vector} $L$
for $l$ in $\Rbar^6$:
\begin{equation}
L=(r,m)\mbox{ with }||r||=1\mbox{ and } r\cdot m=0.
\label{eq_GP}
\end{equation}
As a matter of fact, rather than normalizing $r$, we can choose a weight for $l$,
$w=w(l)=||r||$, using the notation $L_w$ for the associated Pl\"ucker vector. 

\bigskip
In Euclidean 3-space,
a line $R$ that rotates around a fixed axis $A$, sweeps a ruled surface of revolution \cite{quadrics}, denoted by ${\cal H}(R,A)$ (Appendix~\ref{sec_circlin}).
In \cite{lasercalc} it has been observed that the affine circle relation
presented in Theorem~\ref{th_affcomb}
can be transferred to the lines in a system of rulers of a hyperboloid
of revolution. Here we generalize this result to any ruled surface of revolution (proof in Appendix~\ref{sec_circlin}).

\begin{theorem}
\label{th_lines}
Consider four rulers of a ruled surface 
${\cal H}(R,A)$, occurring as intermediate positions of the rotating generator $R\neq A$, represented by normalized Pl\"ucker vectors $(r_i,m_i)$.
where the directions $r_i$ have compatible orientations ($i=1,\dots,4$).
Let us represent the corresponding
rotation angles of these rulers by four points $p_1,\ldots, p_4$ on a circle. Then, the
affine combination $p_4=x_1p_1+x_2p_2+x_3p_3$ ($x_1+x_2+x_3=1$) also applies to the normalized Pl\"ucker vectors:
\begin{equation}
    (r_4,m_4)=x_1 (r_1,m_1)+x_2 (r_2,m_2)+x_3 (r_3,m_3).
    \label{eq_lines}
\end{equation}
\end{theorem}

\section{The weighted circle relation}
\label{sec_weightedpoints}

In the proof of our main result (Theorem~\ref{th_target}), we will need the extension of the affine circle relation to weighted points.

If $D$ belongs to the circle determined by the non-collinear points $A,B,C$ in some Euclidean space, then
Equation~\ref{eq_baryint} translates the relative angles of these points to an affine relation
$D=xA+yB+cZ$. 
But this relation fails if we represent the points by weighted homogeneous coordinate vectors. Besides the fact that affine combinations are not well defined for homogeneous coordinates, we must be aware of the fact that Theorem~\ref{th_affcomb} is a Euclidean property, referring to the concept of a circle, which vaporizes in the context of projective geometry.

However, if we have the discipline to replace homogeneous coordinates by {\em homogeneous coordinate vectors\/} of a fixed weight, then
Equation~\ref{eq_baryint} still holds. For example, if we agree to fix the weights equal to 1, so $A\mapsto \overline{A}=(A,1), B\mapsto \overline{B}=(B,1),\ldots$, then still
$\overline{D}=x\overline{A}+y\overline{B}+z\overline{C}$, because $x+y+z=1$. This is also true for other weight choices $w\neq 0$,
$\overline{A}=(wA,w),\ldots$, as long as the same weight $w$ is used for every point.

As a matter of fact, although Pl\"ucker coordinates are in essence homogeneous line coordinates, we need them to be normalized (or to have equal weights) to make Equation~\ref{eq_lines} hold.

\bigskip
So, let $R_1, R_2, R_3, R_4$ be normalized
Pl\"ucker coordinates for lines that belong to (the same system of rulers of) a ruled quadric of revolution.
Theorem~\ref{th_lines} describes the coefficients of the affine combination 
$R_4=x_1R_1+x_2R_2+x_3R_3$ ($x_1+x_2+x_3=1$) in terms of their relative angles.\\
But what remains from this relation if we intersect
by a random plane ${\cal D}$, and replace the lines $R_i$ by their points $P_i$ of intersection with ${\cal D}$?\\
If the intersecting plane happens to be orthogonal to the axis of the ruled surface of revolution, then it intersects this surface in a circle.
Furthermore, the relative angles between the points match the angles of rotation for the lines. We can easily conclude that in this case the $P_i$ inherit the affine relation between the rulers $R_i$:
$P_4=x_1P_1+x_2P_2+x_3P_3$.\\
But in general, the plane ${\cal D}$ intersects a ruled surface of revolution in a conic. Nevertheless, we can transfer the affine combination between the rulers to the points of intersection, provided that we multiply the coefficients $x_i$ by appropriate weights $w_i$. This is formulated in the next proposition, 
presenting a projective geometry version of the affine circle relation.

\begin{proposition}
\label{th_points}
 Let $L_1, L_2, L_3, L_4$ be  Pl\"ucker vectors that represent four rulers on (the same system) a ruled surface of revolution. Assume that their orientations are
 compatible and that they are equally weighted. 
 Let $L_4=x_1L_1+x_2L_2+x_3L_3$ be their affine circle relation ($x_1+x_2+x_3=1$).\\
 Let ${\cal D}$ be a plane, not parallel to any of the four lines, represented by a vector of plane coordinates $({\bf n},d)$.\\
Let the four points $p_i$ of intersection of the plane with these
four lines be represented by (weighted) coordinate vectors $P_i=w_i(p_i,1)$, where 
\begin{equation}
    w_i={\bf r}_i\cdot {\bf n}. \label{eq_weight}
\end{equation}
Then,
$$P_4=x_1 P_1+x_2 P_2+x_3 P_3.$$
\end{proposition}

\begin{proof}
This is a consequence of the following formula for the (weighted) coordinate vector
$Q$ for the point of intersection $q$
 of a line $L=({\bf r},{\bf m})$ with a plane $({\bf n},d)$.
Let $Q$ be denoted by
$Q=w(q_1,q_2,q_3,1)=(Q_1,Q_2,Q_3,Q_4)$, then
 \begin{eqnarray}
(Q_1,Q_2,Q_3) &=& {\bf n}\times{\bf m} - d {\bf r}\label{eq_inter1}\\
 w=Q_4 &=& {\bf r}\cdot {\bf n}.
\label{eq_planemeetsline}
\end{eqnarray}
The claim is an immediate consequence of the fact that
for a fixed plane, the first three coordinates (Formula~\ref{eq_inter1}) are linear
in $({\bf r},{\bf m})$, and the last coordinate (Formula~\ref{eq_planemeetsline})
in ${\bf r}$.
\end{proof}

{\bf Remark.}
If we work with normalized Pl\"ucker coordinates and normalized plane
coordinates, then weight ${\bf r}\cdot {\bf n}$ of the intersection is the cosine
of the angle made by the (oriented) line and the plane normal.

\section{The congruence model for the two-mirror galvanometric laser scanner}
\label{sec_2MGLS}

\begin{figure}[h]
\begin{center}
\includegraphics[width=5cm]{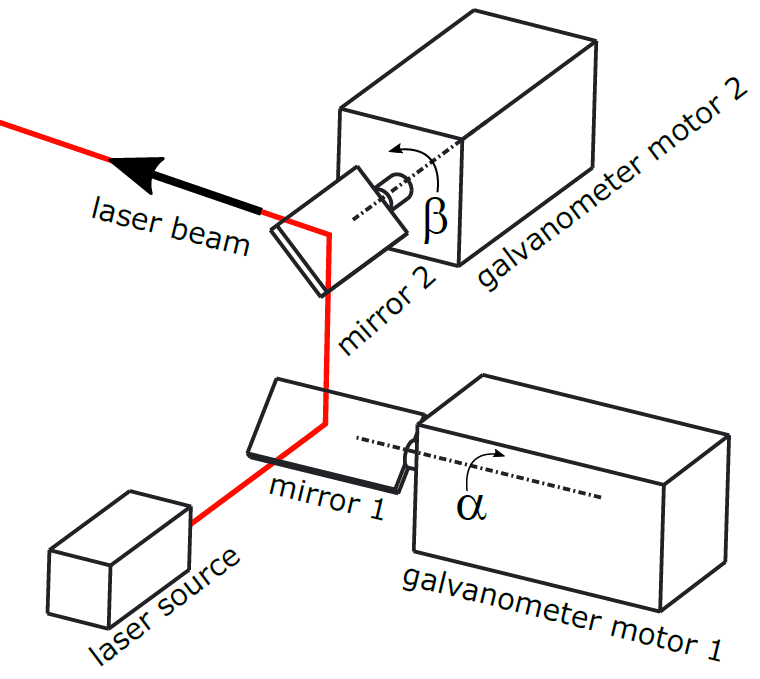}
\end{center}
\caption{The setup of a galvanometric-controlled two-mirror scanner.}
\label{fig_vibro}
\end{figure}

In this section we briefly explain the line congruence model for a galvanometric laser scanner with two mirrors (2M-GLS), as presented in \cite{lasercalc}.
A 2M-GLS is a sensor consisting of a single incoming fixed laser $L$ that is deflected by two sequential mirrors, 
each rotating about an individual axis, denoted by $A$ and $B$ in the order of reflection. The control
of the individual rotating mirrors is typically galvanometric-driven, allowing two independent user parameters, the mirror rotation angles, denoted by
$\alpha$ and $\beta$ respectively. (Figure~\ref{fig_vibro}).

We assume that laser beams and their deflections can be modeled by straight lines, and the mirrors by (flat) planes that contain the axes $A$ and $B$ of rotation.
Let $L(\alpha_0)$ denote the deflection of the fixed incoming laser $L$ by the first mirror in position
${\cal M}(\alpha_0,A)$. Then any other deflection of $L$, by any other position of the first mirror,
can be obtained by rotating
$L(\alpha_0)$ around $A$. So, the laser reflections by the first rotating mirror belong to the same system of rulers
of the ruled surface ${\cal H}(L(\alpha_0),A))$, which is presented in the list of Proposition~\ref{th_hyperb}. Notice that rotating (the undeflected) incoming laser $L$ around $A$ sweeps the same hyperboloid but generates the second system of rulers.

Next, fix $\alpha_0$ and let $L(\alpha_0,\beta)$ denote the deflection of 
$L(\alpha_0)$ by the second mirror in position
${\cal M}(\beta,B)$. The rotation of this second mirror
generates a set of outgoing lasers of the 2M-GLS, once again
sweeping a ruled surface of revolution ${\cal H}(L(\alpha_0,\beta),B))$.

\bigskip
\noindent
{\bf Warning.} For the computation of the affine coefficients
in Theorem~\ref{th_lines} by means of Theorem~\ref{th_affcomb} we should
be aware of the fact that the rotation angles of the rulers
around the axes $A$ and $B$ are twice the angles of the
rotating mirrors.

\bigskip
Proposition~\ref{th_hyperb} immediately implies the structure of the
lasers generated by a 2M-GLS \cite{lasercalc}:

\begin{theorem}
\label{th_hypernet}
The outgoing lasers of a 2M-GLS lie on a family of ruled surfaces of revolution,
possibly degenerate and/or singular, but in general coaxial hyperboloids. Each member
of this family is denoted by
${\cal H}(L(\alpha),B)$ and is generated by an individual laser $L(\alpha)$ that is deflected by the rotating second mirror ${\cal M}(B,\beta)$. In its turn, $L(\alpha)$
is the deflection of the fixed incoming laser $L$ by the first rotating mirror ${\cal M}(A,\alpha)$.
\end{theorem}

In classical (projective) geometry, varieties of lines with two degrees of freedom, such as laser deflections produced by
two rotating mirrors, are called {\em line congruences\/} \cite{LineCongr}. For this case,
we coin the name {\em two-mirror congruence}.

\bigskip
\noindent
{\bf Remarks.} 
\begin{enumerate}
\item The centers of the different hyperboloids ${\cal H}(L(\alpha),B)$ are the points $p(\alpha)$ on $B$ with minimal distance to $L(\alpha)$. They do not coincide (except in degenerate
cases). So, the congruence of laser lines emitted by a two-mirror laser scanner is not a {\em linear line congruence\/} \cite{PW,PoPeRa,PoStu,LineCongr}.
\item 
If we consider the intermediate state of the sensor, after the first rotating mirror 
${\cal M}(A,\alpha)$, 
then the deflected beams of the incoming laser $L$ also lie on a ruled surface of
revolution, ${\cal H}(L,A)$. If we fix the second mirror at position $\beta_1$, 
${\cal M}(B,\beta_1)$, while
rotating the first mirror, then the outgoing lasers sweep the reflection of ${\cal H}(L,A)$ by the mirror
${\cal M}(B,\beta_1)$. Of course, this mirror image is again a ruled surface of revolution, denoted
by ${\cal H}(L,A,B,\beta_1)$.
\end{enumerate}

In \cite{lasercalc} we combined Theorem~\ref{th_lines} and 
Theorem~\ref{th_hypernet} to obtain a
line-based calibration for a 2M-GLS, bypassing the physical intrinsic parameters
of the device (Figure~\ref{fig_vibro}).

\begin{theorem}
\label{th_gridcalib}
A two-mirror laser scanner is intrinsically calibrated by the determination of $3\times 3$ outgoing lasers
$L(\alpha_i,\beta_j)$ corresponding to a grid of $3\times 3$ combinations
$(\alpha_i,\beta_j)$ of two angle triples, one for each mirror ($i=1,2,3$ and $j=1,2,3$).
\end{theorem}

More explicitly, let $(\alpha,\beta)$ be a given pair of mirror angles
generating the outgoing laser
$L(\alpha,\beta)$, represented as a (normalized) Pl\"ucker vector. 
Applying Theorem~\ref{th_lines} to the base
$(2\beta_1,2\beta_2,2\beta_3)$ of line rotation angles,
we obtain the affine coefficients $(x_b(t), y_b(t), z_b(t))$
where the parameter $t$ corresponds to $2\beta$. 
Analogously, the quadruple
$(2\alpha_1,2\alpha_2,2\alpha_3,2\alpha)$ determines the affine circle coefficients $(x_a(s), y_a(s), z_a(s))$,
where the parameter $s$ corresponds to $2\alpha$. 

If we represent the oriented lasers $L_{ij}=L(\alpha_i,\beta_j)$ by normalized Pl\"ucker vectors, 
then the application of
Theorem~\ref{th_lines} yields:
\begin{eqnarray*}
 && x_a(s) \left({x_b(t)L_{11}+y_b(t)L_{12}+z_b(t)L_{13}}\right)\\
&+& y_a(s) \left({x_b(t)L_{21}+y_b(t)L_{22})+z_b(t)L_{23}}\right)\\
&+& z_a(s) \left({x_b(t)L_{31})+y_b(t)L_{32}+z_b(t)L_{33}}\right)
\\
&=& L(\alpha,\beta).
\end{eqnarray*}

{\bf Conclusion:} The congruence model for a 2M-GLS allows predicts the outgoing lasers by means of linear combinations nine measured lasers, which is fast and robust, avoiding any intrinsic calibration.\\
Like every line-based sensor model, it has the advantage that we can reduce
noise and outliers of point measurements by means of robust line fitting \cite{FB}.
Furthermore, a line model facilitates fast and
accurate transformations to other reference frames \cite{ExtrLaser,NPnP,generalpose}.

\section{The 3D target problem for a 2M-GLS}
\label{sec_3Dtarget}

As an application of the linear calculus on the lines of a 2M-congruence model (Section~\ref{sec_2MGLS}), we now present the main contribution of this article: a minimal exact solver for the 3D target problem.\\ 
More precisely, we are given a target point $t$ in the same coordinate frame that is used to obtain the Pl\"ucker vectors for the outgoing lasers. 
The target problem refers
to the challenge to find 
a {\em hitting pair of mirror angles\/} $(\alpha,\beta)$ that generates the given 2M-GLS a laser beam that hits $t$ ($t \in L(\alpha,\beta)$).

Recall that we do not assume any intrinsic calibration of our laser scanner, we only assume that we have a reliable procedure to measure the
outgoing laser beams $L(\alpha_0,\beta_0)$ for any given pair of control parameters (mirror angles).

\bigskip
Let $L(\alpha,\beta)$ be a solution to our target problem, 
then the target $t$ is a point 
on the ruled surface of revolution 
${\cal H}(L(\alpha),B)$ (Theorem~\ref{th_hypernet}). 
The key of our solution is to determine the
correct first hitting mirror angle
$\alpha$ from three outgoing lasers   $L(\alpha_1,\beta_0), L(\alpha_2,\beta_0), L(\alpha_3,\beta_0)$. 
More precisely, we search for
 coefficients $x_\alpha(s)$, $y_\alpha(s)$ and $z_\alpha(s)$ such that
 \begin{equation}
L(\alpha,\beta_0) = 
x_\alpha(s) L(\alpha_1,\beta_0) + y_\alpha(s) L(\alpha_2,\beta_0) + 
z_\alpha(s) L(\alpha_3,\beta_0),
\label{eq_coefal}
\end{equation}
 generates the outgoing laser
$L(\alpha,\beta_0)$ that lies on the ruled surface
${\cal H}(L(\alpha),B)$ that contains the target $t$. 
The appropriate coefficients in Equation~\ref{eq_coefal} are obtained by determining the unknown parameter $s$ in $x_\alpha(s)$, $y_\alpha(s)$ and $z_\alpha(s)$.
The next theorem provides the algebra to determine $s$ and is the main contribution of this paper. 

\begin{theorem}
\label{th_target}
We consider a 2M-GLS represented by a 2M-congruence,
Assume that we are given three outgoing lasers,
$L_1=L(\alpha_1,\beta_0)$, $L_2=L(\alpha_2,\beta_0)$ and $L_3=L(\alpha_3,\beta_0)$, for some fixed second mirror angle $\beta_0$, with their (normalized)
Pl\"ucker coordinates obtained in the same coordinate system as a given target point $t$.
Let $(x_\alpha(s),y_\alpha(s),z_\alpha(s))$ represent affine coefficients given by Equation~\ref{eq_coefal} generating the ruler $L(\alpha,\beta_0)$
that belongs to the quadric of revolution ${\cal H}(L(\alpha),B)$  that contains the target point $t$. 
Then $s$ satisfies
a quartic equation that 
is determined by $t$, the second mirror axis $B$ and three outgoing laser $L(\alpha_i,\beta_0)$ with a common second angle $\beta_0$ and known first mirror control angles $\alpha_1,\alpha_2,\alpha_3$.
\end{theorem}

\begin{proof}
Let ${\cal D}_t$ denote the plane through $t$ and perpendicular to $B$, then $t$ lies on the circle ${\cal C}_t = {\cal D}_t\cap {\cal H}(L(\alpha),B)$,
with center $q_t$ and radius $\rho_t=||t-q_t||$.
Let $P_i$ denote the weighted point of intersection of ${\cal D}_t$ with
$L(\alpha_i,\beta_0)$, with the latter given by normalized Pl\"ucker coordinates $(r_i,m_i)$.\\
From Proposition~\ref{th_points} we learn that the coefficients for $L(\alpha_i,\beta_0)$ as given by Equation~\ref{eq_coefal} can be copied in the linear combination of the weighted coordinate vectors $P_1$, $P_2$ and $P_3$ (Formula~\ref{eq_planemeetsline})
yielding the weighted coordinate vector $P(\alpha,\beta_0)$ of the intersection point $L(\alpha,\beta_0)\cap {\cal D}_t$. Let $p$ denote the Euclidean point associated with 
$P(\alpha,\beta_0)=x_\alpha(s) P_1 + y_\alpha(s) P_2 +  z_\alpha(s) P_3$.
Because $p$ belongs to ${\cal H}(L(\alpha),B)$ and also to the plane ${\cal D}_t$, it lies on the circle ${\cal C}_t$ with center $q_t$ through the target $t$. Consequently, $||p - q_t|| = ||t-q_t||=\rho_t$.

By Theorem~\ref{th_affcomb} we can parametrize the coefficients by 
$$(x_\alpha\; y_\alpha\; z_\alpha) = \frac{(1\; s\; s^2)\cdot U}{(1\; s\; s^2)\cdot N},$$
where
$$U=\left(
\begin{array}{ccc}
0&0&-b^2\\ a^2&-b^2&2b^2-c^2\\-a^2&b^2-c^2&c^2-b^2
\end{array}\right)\;\;\mbox{ and }\;\;
N=\left(
\begin{array}{c}
-b^2\\ a^2+b^2-c^2\\-a^2
\end{array}\right).
$$
with
\begin{eqnarray*}
a^2 &=& 2 - 2C_{23}\\
b^2 &=& 2-2 C_{13}\\
c^2 &=& 2-2C_{12}
\end{eqnarray*}
abbreviating $C_{kl}=\cos(2(\alpha_l - \alpha_k))$. (Recall that the rotation angles of the lasers are twice the rotation angles of the mirror.) 

Notice that in the computation for obtaining $p$ from $P(\alpha,\beta_0)$, namely by dividing the first three homogeneous coordinates by the fourth, we can cancel
$N_s=(1\; s\; s^2)\cdot N$, such that $N$ disappears in the remaining of this story.

For the ease of presentation, we introduce some matrix notations. Let $HP$ denote the $3\times 4$ matrix with the homogeneous coordinates $P_1$, $P_2$ and $P_3$ as respective rows, and let us agree to write $HP_4$ for the fourth column of $HP$, and $HP_{33}$ for the $3\times 3$ matrix that is left after deleting $HP_4$ from $HP$. If we assume to represent $q_t$ as a $1\times 3$ matrix, then we define
\begin{eqnarray*}
S &=& HP_{33} - HP_4\cdot q_t,\\
M &=& S\cdot S^T - \rho^2_t\cdot HP_4\cdot HP_4^T,\\
\Omega &=& U\cdot M\cdot U^T.
\end{eqnarray*}
Now it can be checked that the condition $||p - q_t||^2 = \rho^2_t$ is equivalent to
\begin{equation}
    \Omega_{33}s^4 + 2\Omega_{23}s^3+(\Omega_{22}+2\Omega_{13})s^2
+2\Omega_{12}s+\Omega_{11} = 0.
\label{eq_quartic}
\end{equation}
\end{proof}

{\bf Remarks.}
\begin{enumerate}
\item
From a classical result in Algebra, we know that a quartic equation is the polynomial equation with highest degree that can be solved by a general analytic formula \cite{stewartgalois}. So, Theorem~\ref{th_target} provides a closed formula for
$s$, and from this we can discover a first mirror angle $\alpha$ for generating a target hitting laser. Indeed, the value for $s$ determines the coefficients
$x_\alpha, y_\alpha, z_\alpha$ (Formula~\ref{eq_baryint}). When we represent the used angles $\alpha_1, \alpha_2, \alpha_3$ as points on a circle (only the relative angles matter), and when we 
 combine these points by means of these affine coefficients, we find the circle point that corresponds to $\alpha$.
 \item In general, a quartic equation can have up to 4 solutions for $s$. 
 The side effect is that our
mathematical model might provide multiple (up to 4) solutions for the target problem. 
This is no shortcoming of our method, because from a mathematical point of view
the target point might belong to more than one line of the 2M-congruence, implying
more than one mathematical solution for the posed target problem (generically 4).
Of course, in practical applications, we surely disregard the non-real solutions, and also those angles that are out the rotation range of the physical device. 
The remaining ambiguity is sometimes resolved by selecting the solution nearest to a previous hitting solution for a previous close-by target. 
\end{enumerate}

In order to apply Theorem~\ref{th_target}, we need the second mirror axis $B$, which equals the axis of symmetry of the family of ruled surfaces of revolution ${\cal H}(L(\alpha),B)$ (Theorem~\ref{th_hypernet}). In theory, $B$ can be determined if we are given three outgoing lasers that are generated by a common first mirror angle $\alpha_0$.

\begin{lemma} \label{lemB}
From three given lines $L(\alpha_0,\beta_1), L(\alpha_0,\beta_2),
L(\alpha_0,\beta_3)$ of a 2M-congruence, we can recover the second mirror axis $B$. 
\end{lemma}

\begin{proof}
Following our previous assumptions, the lines $L(\alpha_0,\beta_i)$
$(i=1,\ldots,3)$
of a 2M-congruence are given by normalized Pl\"ucker coordinates 
$(r_i , m_i)$, with the normalized
directions $r_i$ always oriented away from the
second mirror. 

Because the given oriented lines belong to the
ruled surface ${\cal H}(L(\alpha_0),B)$ swept by a rotating oriented
ruler, their normalized directions $r_i$ represent a circle
on the unit sphere with center $c$. Notice that $oc$ is perpendicular to the plane determined by $r_1, r_2, r_3$.
Because this line $oc$ is parallel to the
axis of revolution $B$, it determines
the direction vector $r_B$ of $B$.\\
Next, we intersect the three given lines $L(\alpha_0,\beta_i)$ by an arbitrary plane perpendicular to 
$r_B$\footnote{To avoid technical details, we neglect degenerate cases where the given lines are coplanar.}, yielding three points of
intersection $p_1, p_2, p_3$. The center of the circumscribing
circle of these points yields a reference point of $B$, such that $B$ is completely
determined.
\end{proof}

Once we have computed the second axis $B$,
we know most of the ingredients of Equation~\ref{eq_quartic}. Indeed, we can easily
\begin{enumerate}
    \item determine ${\cal D}_t$, the plane through the target $t$ and perpendicular to $B$,
    \item obtain the point $q_t={\cal D}_t\cap B$,
    \item compute the distance $\rho_t$ between the target $t$ and the axis $B$,
    \item and compute the weighted points of intersection $P_i$ of the plane ${\cal D}_t$ with three given outgoing lasers $L(\alpha_i,\beta_0)$.
\end{enumerate}

{\bf Remark.} In order to completely compose the quartic equation \ref{eq_quartic} of
Theorem~\ref{th_target} we need to know the mirror angles associated with the measured outgoing lasers (or equivalently,
the rotation angles of the deflected lasers). 
Mostly, this information is provided by the user's interface of the GLS device. Sometimes we need to convert the voltages of the galvanic driver to mirror angles. By measuring outgoing lasers, we can test the reliability of the angles that
are provided by the manufacturer\footnote{In our experiments we use a 
two-sided t-test.}.\\  
In case that the given angles appear to be unreliable, we have to cope with the pitiful task to train or compute a mapping between the pairs of input parameters and the geometric rotation angles \cite{volt2deg}.
Fortunately, we never encountered this situation. Furthermore,
a common thread in our experimental observations was the stability of the affine circle relation with respect to angle noise and model deviation.
So from now on,
we assume that the (relative) angles of rotation are available.

\bigskip
Now we are in the final stretch towards the solution of the problem.
Again, let ${\cal C}_t$ denote the circle in the
plane ${\cal D}_t$ with center $q_t$, radius $\rho_t$, hence containing the target $t$. 
The determination of the parameter $s$ by the quartic equation of Theorem~\ref{th_target} provides the requested first hitting angle $\alpha$. Furthermore, it delivers the coefficients for $P_1, P_2, P_3$ that gives us $P(\alpha,\beta_0)$, the homogeneous coordinates of the point $p$ of intersection of $L(\alpha,\beta_0)$
with the plane ${\cal D}_t$. The determination of $\beta$ can now immediately done by adding to or subtracting from $\beta_0$ the angle between $t$ and $p$ on ${\cal C}_t$
(viewed by $q_t$).

The sign of this latter angle is certainly an issue, but the orientation for ascending or descending angles can be settled by choosing the
orientation of the recovered $r_B$ compatible with the positive rotation
sense around $B$.

Notice that the previous remark with respect to the knowledge of the control angles, or the mapping between the interface parameters and the geometric rotation angles, is also relevant for the determination of the second angle $\beta$.

\bigskip
Combining Lemma~\ref{lemB} and Theorem~\ref{th_target}, 
we conclude in the main theorem of this article.

\begin{theorem}
    \label{th_main}
    Given a set of lines ${\cal L}= 
    \{L_k=L(\alpha,\beta)\,|\,
    k=1,\ldots n\}$ belonging to the line congruence of a 2M-GLS, with known angle pairs $(\alpha,\beta)$. Assume that ${\cal L}$ contains at least 3 lines sharing the same 
    $\alpha$ and at least 3 lines sharing the same $\beta$. Then there is an exact analytic solution for the target problem.\\
    Consequently, the minimal required data set of known outgoing lasers to solve the target problem equals 5.
\end{theorem}

\begin{proof}
Recall from Lemma~\ref{lemB} that the
knowledge of
outgoing lasers for at least three angles $(\beta_1,\beta_2,\beta_3)$ 
in combination with one fixed $\alpha_0$, is sufficient to recover the second axis $B$. If we moreover assume that we know the angle pairs of the given outgoing lasers, then the quartic equation \ref{eq_quartic} is completely determined once three outgoing laser $L(\alpha_1,\beta_0),L(\alpha_2,\beta_0),L(\alpha_3,\beta_0)$ are available that share the same second angle $\beta_0$ (Theorem~\ref{th_target}). Above we explained how a hitting angle pair 
$(\alpha,\beta)$ can be deduced from a root $s$ of equation~\ref{eq_quartic}.   

In order to obtain a minimal solver we can be
opportunistic and select $\beta_0$ as one of $(\beta_1,\beta_2,\beta_3)$,
and $\alpha_0$ as one of
$(\alpha_1,\alpha_2,\alpha_3)$.
\end{proof}

\bigskip
The {\em order\/} of a line congruence is defined as the number of lines of this congruence that
passes to a generic point in 3-space
\cite{LineCongr}. From Theorem~\ref{th_target} we learn that the
angle pairs for the mirrors of a 2M-GLS that generate a laser deflection that hits a given target
point are in one-one correspondence with the roots of a quartic
equation. This observation immediately implies the following nice theoretical
result. 

\begin{corollary}
A non-singular 2M-congruence has order 4.
\end{corollary}

 Section~\ref{sec_algo} provides some algorithmic details and suggestions
how to implement the
minimal solver (provided by Theorem~\ref{th_main}) in a practical context
with a redundant set of measurements.

\section{From a minimal analytic solution toward
an efficient practical algorithm}
\label{sec_algo}

For a given 2M-GLS, we assume that we are able to measure outgoing lasers as mathematical lines, in some spatial reference frame. 
In our setup these measurements are always arranged such that 
the outgoing lasers
are generated by a grid of $n_1\times n_2$
angle pairs $(\alpha_i,\beta_j)$. This means
that the observed lasers are created by all combinations 
$$\{ \alpha_1,\ldots \alpha_{n_1}\}\times \{ \beta_1,\ldots \beta_{n_2}\}$$ of
a set of $n_1$ angles associated with
positions of the first mirror and a
set of $n_2$ angles for the second mirror. The resulting set ${\cal L}$
of $n=n_1\cdot n_2$ lines will be called an $n_1\times n_2$ grid of lasers. We let
$\alpha({\cal L})=\{ \alpha_1,\ldots \alpha_{n_1}\}$ denote the set of selected angles for the first mirror,
and $\beta({\cal L})=\{ \beta_1,\ldots \beta_{n_2}\}$ for the second mirror.

We will always assume that $n_1\ge 3$ and $n_2\ge 3$, so that the measurement data contain at least one $3\times 3$ laser subgrid, 
implying that every outgoing laser of the given 2M-GLS can be computed by the measured lasers as explained in \cite{lasercalc} and Theorem~\ref{th_gridcalib}.

Each measured outgoing laser $L_i$ is represented by its normalized Pl\"ucker coordinates $R_i = (r_i , m_i)$. The normalized
directions are always oriented consistent
with the laser direction (away from the
second mirror).

\bigskip
{\bf Work in the preprocessing phase:}

\begin{enumerate}
\item[{\bf P1.}] Recovering the direction $r_B$ of the second mirror axis.\\
This is basically done as in the proof of Lemma~\ref{lemB}, but numerically supported by the availability of several ($n_1$) coaxial hyperboloids and $n_2$ lines per hyperboloid \cite{lasercalc}.
\item[{\bf P2.}] Correcting the directions of the measured lasers, compatible with the
2M-congruence model.\\
We refer to \cite{lasercalc}. For this we need the recovered $r_B$ but also the
control angles $\alpha({\cal L})$ and $\beta({\cal L})$ (see remark after
Theorem~\ref{th_target}).
\item[{\bf P3.}] Correcting the measured lasers:\\ 
The lasers have been measured by means of several laser dots (Appendix~\ref{sec_exp}). Unlike \cite{lasercalc} we prefer to rely on the mean of these data points as reference point for each laser, rather than correcting the lasers to the congruence model. In this way we avoid model noise.
\item[{\bf P4.}] Recovering the axis $B$:\\
The direction $r_B$ was recovered earlier. A reliable point on $B$ is determined by means of the corrected lasers, described in the proof of
Lemma~\ref{lemB}.
\item[{\bf P5.}] Selecting the best performing
$3\times 3$ subgrids:\\
It appears that an accurate solution for the target problem is provided by a restricted collection of $3\times 3$ subgrids of the $n_1\times n_2$ laser data set. Typically, selecting the top 3 of best performing $3\times 3$ subgrids appears to be sufficient, we never encountered a situation where more than 6 of these subgrids were relevant.\\
Regarding $3\times 3$ laser grids is a little bit larger than needed for the minimal solver of Theorem~\ref{th_main},
but this format enables us to determine
their quality in predicting the remaining lasers in our data set. Our experiments reveal that this prediction quality is an excellent indicator for their performance in hitting targets.
\item[{\bf P6.}] Computing the $U$ for obtaining the $\Omega$ that determines
Equation~\ref{eq_quartic}:\\
This can be done for each triple out of $\alpha({\cal L})$ that appears in one of the selected $3\times 3$ subgrids.
\end{enumerate}

{\bf The list of basic operations per target query:}

\bigskip
Assuming the knowledge of the second mirror axis $B$ (P1 - P5), we can directly apply Theorem~\ref{th_target} on a triple of outgoing lasers 
that share the same second angle $\beta_0$:

\begin{enumerate}
    \item[{\bf BO1.}] Determine the plane ${\cal D}_t$.
    \item[{\bf BO2.}] Compute the point of intersection $q_t$ of 
    ${\cal D}_t$ with $B$.
    \item[{\bf BO3.}] Determine the distance between $\rho_t$ between the target $t$ and $q_t$.
    \item[{\bf BO4.}] Compute the weighted intersections of ${\cal D}_t$ with the three given lasers that share $\beta_0$ ($\to HP$).
    \item[{\bf BO5.}] Construct and solve Equation~\ref{eq_quartic}
    (with $U$ already provided by P6).
    \item[{\bf BO6.}] Select the relevant root $s$ of this quartic, yielding affine circle coefficients for the weighted points in $HP$ that determine a point $p$ on ${\cal D}_t$.
    \item[{\bf BO7.}] Convert this root $s$ to a first mirror angle $\alpha$.
    \item[{\bf BO8.}] Determine a second mirror angle $\beta$ by means of adding to $\beta_0$ the signed angle between $t$ and $p$ as viewed from $q_t$.
\end{enumerate}

 We recommend to execute these basic operations on a $3\times 3$ subgrid that has been selected during preprocessing step P5, based on its reliability. This means that we repeat the previous list three times, once for each $\beta_0$ present in this set of $3\times 3$ lasers.\\
 Of course, only one target is aimed, so $q_t$ and $\rho_t$ have to be computed only once. 
 Also, notice that the three provided triples in a $3\times 3$ laser grid, $L(\alpha_1,\beta_0), L(\alpha_2,\beta_0), L(\alpha_3,\beta_0)$, share the same $U$ (precomputed in P6). 

 Considering the small number of basis operations for a query target that are executed for a $3\times 3$
 grid (not more than 20), we can afford an implementation with a top 3 (up to 6) of the best performing $3\times 3$ grids (Appendix~\ref{sec_exp}).

\bigskip A more detailed report of our experiments can be found in Appendix~\ref{sec_exp}. In this section we
give a short list of the results.
\begin{itemize}
    \item The accuracy of the recovered direction of the second axis $B$, as described in the proof of Lemma~\ref{lemB}, can be directly evaluated in a simulated environment (Figure~\ref{fig_recaxB}). Using a measured laser grid with recommended size $6\times 10$ the expected direction error (in degrees) is $50\%$ of the level of measurement noise (unit of standard deviation equals normalization unit of $r_B$).
    \item An indirect (but perhaps more relevant) way to measure this error is by evaluating the
    corrections of the measured laser directions, which are considerably supported by the recovered $r_B$ \cite{lasercalc}. These laser direction corrections can
    be evaluated by means of the quality of the $3\times 3$ subgrids of corrected lasers regarding their performance in predicting the remaining measured lasers (corrected or not). The results in the real experiments are comparable to the synthetic experiments
    (Figure~\ref{fig_corvsnon} and 
    Figure~\ref{fig_tripgen}). The expected error to predict remaining corrected lasers
    is about $25\%$ of the standard deviation of the measurement noise. This error is measured by intersecting with a test plane,
    somewhere half way the workspace depth.
    The prediction error for remaining uncorrected lasers (using corrected $3\times 3$ basegrids) appears to be not much larger. We can consider this as a strong argument in favor of the 2M-congruence model and the robustness of the affine circle relations.
    \item Figure~\ref{fig_simexp} and
    Figure~\ref{fig_targetscores} show the results of the implementation of the algorithm explained in Section~\ref{sec_algo}, in synthetic and real experiments respectively. 
    One way to evaluate the computed hitting angle pair $(\alpha,\beta)$ is by considering the recovery error for $\alpha$.  We observe that the results of our real experiments correspond to the
    results of synthetic experiments with the measurement noise simulated by a Gaussian with 
    $\sigma = 0.2$ cm. \\
    Using the top of the best three performing $3\times 3$ (corrected) basegrids, we obtain an expected
    error of $2\times 10^{-4}$ radians for the first mirror angle $\alpha$.
\end{itemize}

\section{Conclusions and future research}

We presented an exact analytic solution of the 3D target problem for a 2M-GLS, assuming the congruence model as introduced in \cite{lasercalc}.
More precisely, for a given 3D target point $t$, Theorem~\ref{th_main} proves how to analytically  determine the pairs of mirror angles that generate an
outgoing laser that contains $t$. 
This result only needs the knowledge of a minimal set of 5 outgoing lasers with known mirror angle pairs, without requiring  any intrinsic GLS precalibration. 
A necessary condition
to apply Theorem~\ref{th_main} is that the given data set contains 3 lasers generated by the same first mirror angle, and three lasers that share the same second mirror angle. 

The core of the exact analytic solution are the roots of the 4-degree-polynomial that is presented by Theorem~\ref{th_target}. This implies that in the theoretical congruence model we find 4 solutions for the target problem. Generically, a 2M-congruence contains 4 lines that go through a given 3D point. Not all these solutions are feasible in applications with a real world GLS (non-real solutions of the quartic equation, lines in the congruence that extend laser rays behind the mirrors, angle pair solutions beyond the galvanometric range of the physical GLS, \ldots).\\
The issue of multiple solutions is subject for further research. It would be interesting to classify different geometric design choices of a 
2M-GLS in combination with possible target regions with respect to the number and the nature of the multiple hitting solutions. An alternative deflection trajectory for hitting the target by the outgoing laser might be convenient in certain applications. 

The underlying reason that we succeeded to present an analytic solution is the linearity of the affine circle relation 
(Theorem~\ref{th_affcomb}) and its generalization to ruled surfaces
of revolution (Theorem~\ref{th_lines}) and to weighted points of 
intersection by a plane (Proposition~\ref{th_points}). We believe that the impact of the latter observation should be investigated in several applications, since it provides linear relations between the hitting points of a rotating laser (lidar) on a planar surface, hence on their images captured by a pinhole camera. 

In addition, because this circle relation appears to be very robust under laser measurement noise,
under uncertainty of the exact values of the rotation angles and under
aberrations of the physical GLS with respect to the congruence model, 
Theorem~\ref{th_main} implies a fast, accurate and robust procedure for hitting target points.
In Section~\ref{sec_algo} we give suggestions to implement this main theorem into a practical algorithm.
In our real experiments
we used a recent accurate procedure for measuring lasers \cite{UncertainLasMeas}. In spite of this accuracy,
our synthetic and real experiments (Appendix~\ref{sec_exp})
confirmed better results if the measurement data are corrected to be more compatible with a 2M-congruence. 
for this purpose we recommend a data set of
$n_1\times n_2$ outgoing lasers with $n_1\ge 8$ and $n_2\ge 6$.
Notice that in this article we preferred a partial 2M-correction to a complete 2M-congruence fitting, avoiding model noise. However, future work will investigate alternative methods for 2M-congruence fitting.
    
In our experiments we applied Theorem~\ref{th_main} on 9 measured lasers
corresponding to a $3\times 3$ grid of angle pairs that combine three
first mirror angles with three second mirror angles, rather than on the minimal 
sufficient set of 5 lasers. The availability
of such $3\times 3$ laser grids is a logical assumption, not at least
because they provide a line-based calibration of the involved GLS
as proposed in \cite{lasercalc}. This enables us to average three
recoveries for $\alpha$ and three for $\beta$. The extra computation time can be neglected, because the construction of the quartics for different different $\beta$-angles contains common work, such as the use the same $\alpha$-triple (Equation~\ref{eq_quartic}). But an important motivation
for using $3\times 3$ measured laser grids is that their
quality can be evaluated by computing
their performance to predict the remaining measured lasers.
We clearly observed a correlation between the prediction quality of a $3\times 3$ laser grid and its accuracy performance to hit target queries.
Given a measurement set of an $n_1\times n_2$ laser grid, we can choose to deliver the mean of the recovered $(\alpha,\beta)$ target hitting pairs obtained by all $3\times 3$ subgrids. But in Appendix~\ref{sec_exp} we report our observation that restricting to the top $3\times 3$ laser
grids with highest quality gives better hit accuracy, and it saves 
considerable time. Indeed, restricting to the top 3 of best performing $3\times 3$ basegrids
seems to be fine in situations with reasonable measurement noise. In more noisy conditions, one
might prefer to consider up to 6 best performing
basegrids (Appendix~\ref{sec_exp}).
Once again, these observations need further investigation to understand
what is going on.

A remarkable conclusion for our real experiments, is that a point target is missed by the computed laser line by an error varying from 2 to 5 mm. This is within the physical tolerance of the laser dot diameter and the spatial localization of the target.

From the application point of view, the ultimate purpose is to hit a moving target point in real time.
In our pipeline, the bottleneck is the determination of the accurate
locations of the targets, which is outside the scope of this article.
Once the target has been given, the computation of the hitting
angle pair is immediate. Note that most of the work can be done in preprocessing the $n_1\times n_2$ laser measurements, as explained in Section~\ref{sec_algo}.
In this section we have also listed the not more than 20 basic operations per
selected $3\times 3$ grid that have to be executed for each query target.

\begin{appendices}
\section{Extending the circle relation to ruled surfaces of revolution}
\label{sec_circlin}

In Euclidean 3-space,
a line $R$ that rotates around a fixed axis $A$, sweeps a ruled surface of revolution \cite{quadrics}, denoted by ${\cal H}(R,A)$.
Here we assume that $R\neq A$.
This surface can be considered as the union of lines, representing the intermediate positions of the generating line $R$ during its complete $360^\circ$ turn.

But the same surface can be equally well 
considered as the union of circles ${\cal C}_p$,
each of which is the trajectory of some point on the generating line $R$,
centered at $p$ and perpendicular to the axis of rotation $A$.
The smallest of these circles is ${\cal C}_q$ with $q$ on $R$ closest to $A$, and is called the {\em gorge circle\/} of this surface of revolution. To facilitate later
reference, we now give the list of possible cases: 

\begin{proposition}
\label{th_hyperb}
${}$
\begin{enumerate}
\item $R\cap A =\emptyset$ and $R\perp A$:\\
$\Rightarrow$ ${\cal H}(R,A)$ degenerates into the planar set of 
lines tangent to the gorge circle ${\cal C}_q$. 
\item $R\cap A =\{ p\}$ and $R\perp A$:\\
$\Rightarrow$ ${\cal H}(R,A)$ degenerates 
into a flat pencil with center $p$.
\item $R\cap A =\emptyset$ and $R\parallel A$:\\
$\Rightarrow$ $R$ generates a singular quadric: a cylinder with axis $A$
composed by an infinite number of (identical) gorge circles. 
\item $R\cap A =\{ p\}$ and $R\not\perp A$:\\ 
$\Rightarrow$ $R$ generates a singular quadric: ${\cal H}(R,A)$ is a circular cone. The gorge circle ${\cal C}_p$ contracts to a single point ($=$ top $p$).
\item $R\cap A = \emptyset$ and $R\nparallel A$ and $R\not\perp A$:\\
$\Rightarrow$ $R$ sweeps one system of rulers of
a one-sheeted hyperboloid of revolution  ${\cal H}(R,A)$. The gorge circle of ${\cal H}(R,A)$ is given by ${\cal C}_p$, with $p$ the point on $R$ with minimal distance to $A$.
\end{enumerate}
\end{proposition}

In \cite{lasercalc} it has been observed that the affine circle relation
presented in Theorem~\ref{th_affcomb}
can be transferred to the lines in a system of rulers of a hyperboloid
of revolution. Here follows a new proof for a slight extension of this theorem,
generalizing the result to any ruled surface of revolution.

To this end, we have to introduce the exterior product of homogeneous coordinate vectors. Let $p$ and $q$ be a pair of different points in 3-space, determining a
line $l=pq$. If we choose fixed vectors with homogeneous coordinates for these points,
$$P=(P_1,P_2,P_3,P_4)=w_P(p_1,p_2,p_3,1)\mbox{ and }
Q=(Q_1,Q_2,Q_3,Q_4)=w_Q(q_1,q_2,q_3,1)$$ 
then there exists an anti-symmetric bilinear
operation (the exterior product $\wedge$) to compute a Pl\"ucker vector $L$
for $l$: 
\begin{equation}
L= P\wedge Q = (L_{41},L_{42},L_{43},L_{23},L_{31},L_{12})
\mbox{ with } L_{ij}=\left|
\begin{array}{cc} P_i&P_j\\ Q_i&Q_j \end{array}\right| .
\label{eq_extprod}
\end{equation}

{\bf Remark.}
In general, Formula~\ref{eq_extprod} does not produce a normalized Pl\"ucker
vector. For example,
if $P$ and $Q$ represent Euclidean points (not at infinity), and if
$w(P)=w(Q)=1$, then the weight of $L= P\wedge Q$, defined by $||(L_{41},L_{42},L_{43})||$, equals the Euclidean distance
between $p$ and $q$.

\begin{theorem}
Consider four rulers of a ruled surface 
${\cal H}(R,A)$, occurring as intermediate positions of the rotating generator $R\neq A$, represented by normalized Pl\"ucker vectors $(r_i,m_i)$.
where the directions $r_i$ have compatible orientations ($i=1,\dots,4$).
Let us represent the corresponding
rotation angles of these rulers by four points $p_1,\ldots, p_4$ on a circle. Then, the
affine combination $p_4=xp_1+yp_2+zp_3$ ($x+y+z=1$) also applies to the normalized Pl\"ucker vectors:
\begin{equation}
    (r_4,m_4)=x (r_1,m_1)+y (r_2,m_2)+z (r_3,m_3).
\end{equation}
\end{theorem}

\begin{proof}

In the first case of Proposition~\ref{th_hyperb}, the rulers $L_i$ lie
in some plane and are tangent to the same circle 
${\cal C}$. The points of tangency $q_1, q_2, q_3, q_4$
have the same relative angles as the points, $p_i$, 
equal to the relative angles between the directions $r_i$ of these
tangents. So the relation $r_4=xr_1+yr_2+zr_3$ follows immediately.
Without loss of generality, we
can assume that the circle ${\cal C}$ is centered at the origin (\cite{lasercalc}).
Consequently, all these rulers have identical moments $m_i=q_i\times r_i$,
perpendicular to the supporting plane, with their norm $||m_i||$
equal to the radius of ${\cal C}$. 
So, $L_4=x_1L_1+x_2L_2+x_3L_3$,
with $L_i=(r_i,m_i)$.
The arguments for case 2 (flat pencil) are very similar but more simple,
because each moment $m_i$ equals $(0,0,0)$.

The rulers $L_i$ of a cylinder (case 3) share the same direction $r$. If we choose the points of reference $q_i$ equal to the points of intersection of the rulers $L_i$ with a perpendicular plane, then these $q_i$ satisfy the same circle relation as
the $p_i$: $q_4=xq_1+yq_2+zq_3$. So this is also true for the moments
$m_i = q_i\times r$ due to the bilinearity of the cross product.\\ 
Hence $(r,m_4)=x (r,m_1)+y (r,m_2)+z (r,m_3)$. 

The Pl\"ucker vectors $L_i$ for the rulers in cases 4 (circular cone) of Proposition~\ref{th_hyperb} are obtained by the exterior product
$L_i=T\wedge Q_i$, with $T$ the fixed coordinate vector of the top and with coordinate
vectors $Q_i$ representing points $q_i$
on a ground circle. 
If we choose $w(Q_i)=1$ (or all equal), then we can copy paste the
given affine combination for $p_i$ to $Q_i$:
$$Q_4=x_1Q_1+x_2Q_2+x_3Q_3.$$
If we represent the four associated rulers by the
Pl\"ucker vectors $L_i=T\wedge Q_i$, then 
due to the bilinearity of $\wedge$ (Formula~\ref{eq_extprod}:
\begin{eqnarray*}
L_4 &=& T\wedge Q_4=T\wedge(xQ_1+yQ_2+zQ_3)\\
&=& x(T\wedge Q_1) + y(T\wedge Q_2) + z(T\wedge Q_3)\\
&=& xL_1+yL_2+zL_3.
\end{eqnarray*}
For a circular cone, the top is equidistant to
each point $q_i$. Consequently, all the $L_i=T\wedge Q_i$ share the same weight,
such that the circular relation is satisfied by each quadruple of equally weighted
rulers, e.g. when they are all normalized.

Finally, (the most general) situation, case 5 of
Proposition~\ref{th_hyperb}, has been proven in \cite{lasercalc}. But it also follows from the fact that each ruler $L$ of a ruled hyperboloid of revolution has a normalized Pl\"ucker vector that can be written as a linear combination of the
normalized Pl\"ucker vectors $L^\perp$ and $L^\parallel$, 
with $L^\perp\perp A$ tangent to the gorge circle of
${\cal H}(R,A)$, and with $L^\parallel\parallel A$:
$$(r_i,m_i) = a (r_i^\perp,m_i^\perp) + b (r^\parallel_i,m_i^\parallel),$$
with the same coefficients $a$ and $b$ (determined by the slope of the hyperboloid).
The components $L_i^\perp$ are the tangents of a circle (case 1), while
the components $L_i^\parallel$ are the rulers of a cylinder (case 3), subject to the
same rotation angles, satisfying the same affine circle relation. As the latter is 
a linear relation, it can be lifted to the hyperboloid rulers $L_i$.

\end{proof}

\section{Experiments}
\label{sec_exp}

\subsection{Synthetic experiments}
\label{sec_synthexp}

We simulated a 2M-GLS by a Euclidean model. 
(Figure~\ref{fig_vibro}). In this way, the generated ground truth lasers are lines of a 2M-congruence (Theorem~\ref{th_hypernet}).
We are aware of the fact that we neglect features of real devices (including imperfect mirror rotations and deflections). 

The objective of this section is not to validate the target algorithm, as this has already been done by proving Theorem~\ref{th_main}
(under the assumption of a 2M-congruence model). Rather, in this section we investigate the sensitivity of the separate steps in the algorithm, comparing and deciding between the different choices that we can make. As a result we obtain a reliable pipeline implementation of the target algorithm, to apply in the real experiments (Appendix~\ref{sec_realexp}).

To this end, the scale and the geometry (relative positions of the mirror axes and the incoming laser) of the Euclidean simulation model is similar to the GLS that was used in the real experiments of Appendix~\ref{sec_realexp},
allowing us to compare simulation units with
world units. 
The workspace depth in our simulations
is similar to the one in the real experiments 
(more or less 2 m).

\bigskip
The noise in the synthetic experiments is introduced by simulating our procedure to measure lasers in the real experiments. More precisely, for a given choice of both mirror positions (fixed angle pair) we measure the resulting laser by means of its intersections with a mobile (white)board, placed at several positions. At each position, the board is hit by the laser in a visible laserdot, actually a point cloud with a diameter of about 5 mm, which will be reduced to and
represented as one 3D-point in the world reference frame. Finally, we obtain the Pl\"ucker coordinates of the laser by a best line-fitting procedure. In our synthetic experiments we simulate the mobile whiteboard by computing the intersections of the ground truth lasers by 6 to 10 planes (within working distance), We add Gaussian noise to these points of intersection. We increased the noise variance up to $\sigma=1$ cm,. So, we also considered overnoised simulations, but on the other hand we did not simulate the structural deviation of a real GLS from the 2M-congruence model. Anyway, the corresponding best-line-fits provide a set of noisy lines.\\ 
We assume that we know the mirror angles that correspond to the measured laser. In the reported results we always executed 30 runs at each noise level.

\begin{figure}[h]
\includegraphics[width=\textwidth]{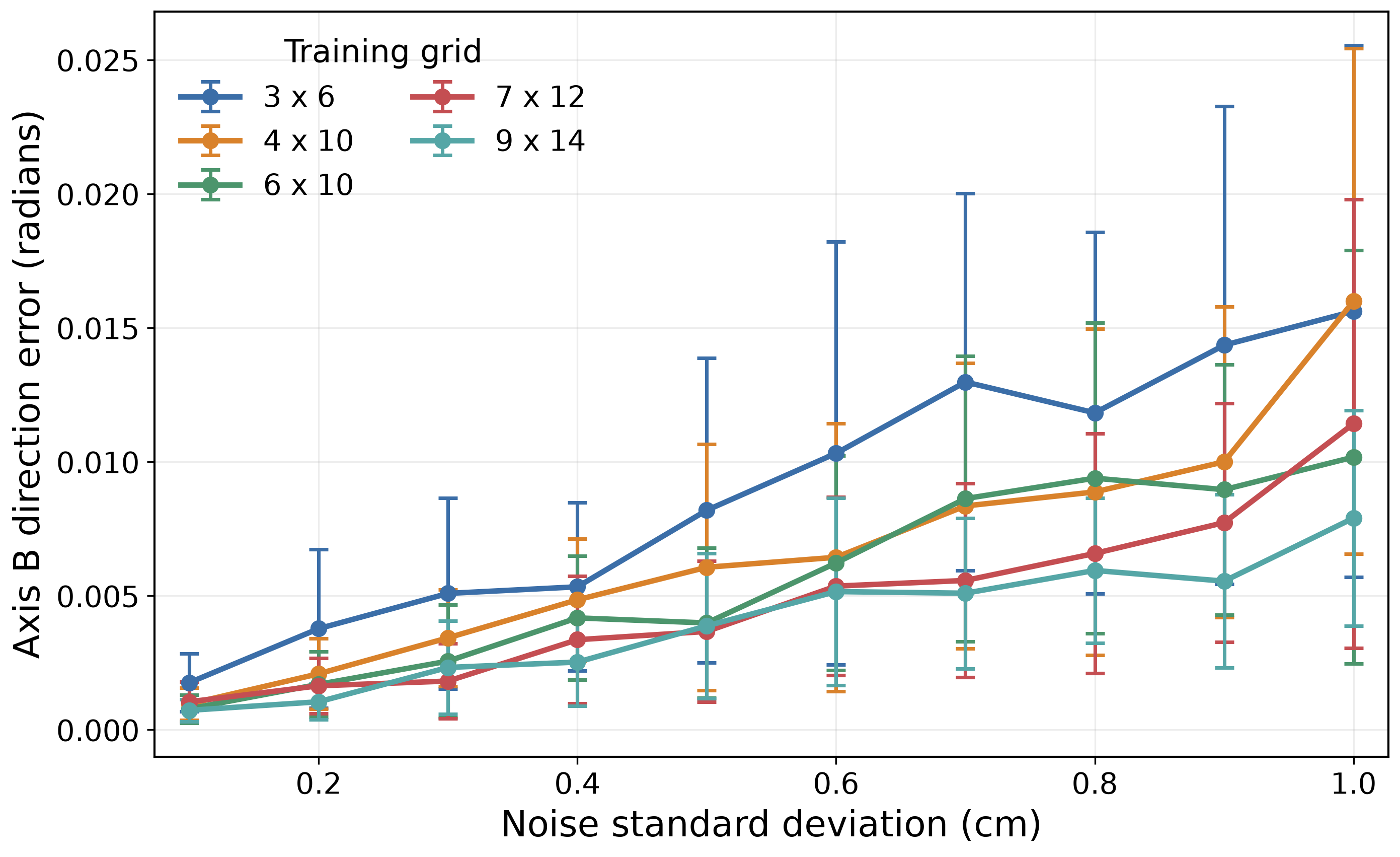}
\caption{Recovery accuracy of the direction of the second mirror axis in synthetic experiments. The curves show the mean angular error for selected training grid sizes as a function of the simulated measurement noise; error bars indicate one standard deviation.}
\label{fig_recaxB}
\end{figure}

\bigskip 
During each simulation run for each noise level we generate a grid of 
$n_1\times n_2$ laser lines as input for the algorithm described in Section~\ref{sec_algo}. The first preprocessing step {\bf P1} is the recovery of the direction of $B$ (second mirror axis) as explained in the proof of Lemma~\ref{lemB}. In Figure~\ref{fig_recaxB} we show the results for a different number of angle pairs ($n_1\times n_2$), and conclude that
a restricted number of laser measurements are sufficient to obtain an accurate result. 

Increasing $n_1$ seems to be unnecessary, 5 or 6 positions of the first mirror will do. For the second mirror, more positions are recommended, from 8 to 10, providing more rulers for the individual hyperboloids with central axis $B$. Be aware of the fact that most GLS devices have an angle range not much more than $40^\circ$. Increasing the number of observation angles might cause two adjacent measured lasers to be too close to each other.

\bigskip 
As explained in Section~\ref{sec_algo},
the next preprocessing steps {\bf P2} and {\bf P3} aim to correct the noisy laser measurements, obtaining laser directions that are compatible with the theoretical 2M-congruence. Since the latter is the 
ground truth in the simulations, it is no surprise that these corrections
effectively improve the measurements, bringing them closer to the
ground truth lasers. But care have to be taken to jump to conclusions for real world devices, where the 2M-congruence model cannot be taken for granted. That is why we propose an alternative evaluation to compare the given laser measurements with the corrected lasers, 

 For both the original as for the corrected lasers, we select $3\times 3$ subgrids and evaluate their ability to predict the other lasers (Theorem~\ref{th_gridcalib}). As we want to avoid that the evaluation of a $3\times 3$ grid is affected by outliers or poorly measured lasers, we compute the score by means of the best predictions according to the RANSAC strategy. The prediction error between a predicted line and a (corrected) measured line has been measured by the distance between points of intersection with a test (somewhere half way the workspace depth). 
 
\begin{figure}[h]
\includegraphics[width=\textwidth]{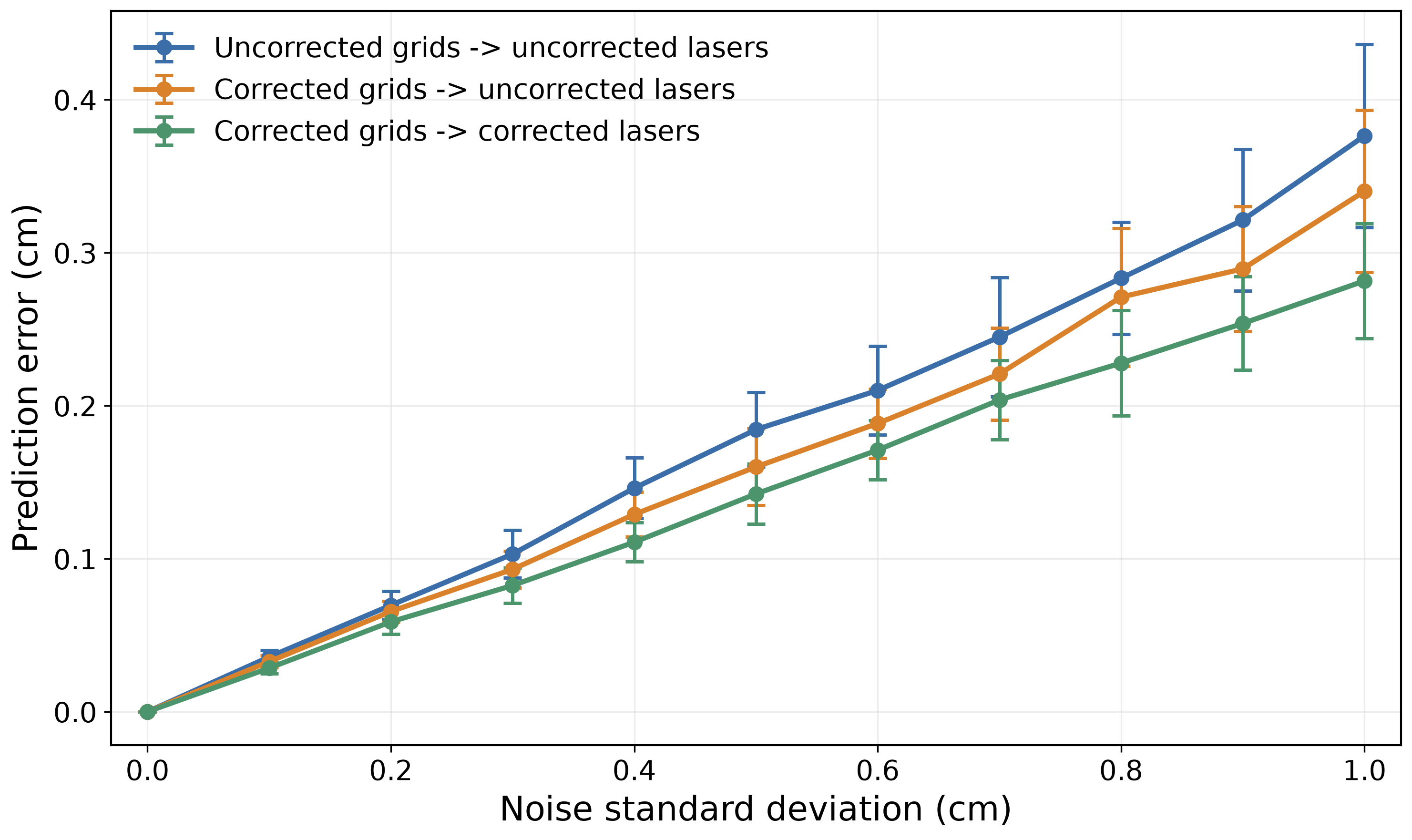}
\caption{Prediction performance of $3\times3$ basegrids in synthetic experiments, comparing uncorrected laser measurements with corrected measurements. The correction improves consistency with the two-mirror congruence model, both when predicting corrected lasers and when predicting the original uncorrected measurements.}
\label{fig_corvsnon}
\end{figure}

 Because the corrected lines are more consistent with the 2M-congruence model, it is no surprise that $3\times 3$ subgrids from the corrected laser set predict the other corrected lasers better than the non-corrected $3\times 3$ grids do for the non-corrected lasers. But it appears that the corrected $3\times 3$ grids even outperform the non-corrected lasers in predicting the rest of the other non-corrected lasers. This is a strong argument in favor of the correction of the measurement data.
The results presented in Figure~\ref{fig_corvsnon} show the means and the standard deviations of the prediction errors for $3\times 3$ subgrids of a $6\times 8$ data set of laser measurements. 

\bigskip
An additional observation is that also the prediction performance of the non-corrected noisy lines appears to be not bad at all, although their relative rotation angles (w.r.t. the second mirror axis) differ from the given angles used in the coefficients of Theorem~\ref{th_gridcalib}. This robustness of the affine circle relations (Theorem~\ref{th_affcomb}) justify to apply the 2M-congruence model for real world devices as well (Appendix~\ref{sec_realexp}).

\begin{figure}[h]
\includegraphics[width=\textwidth]{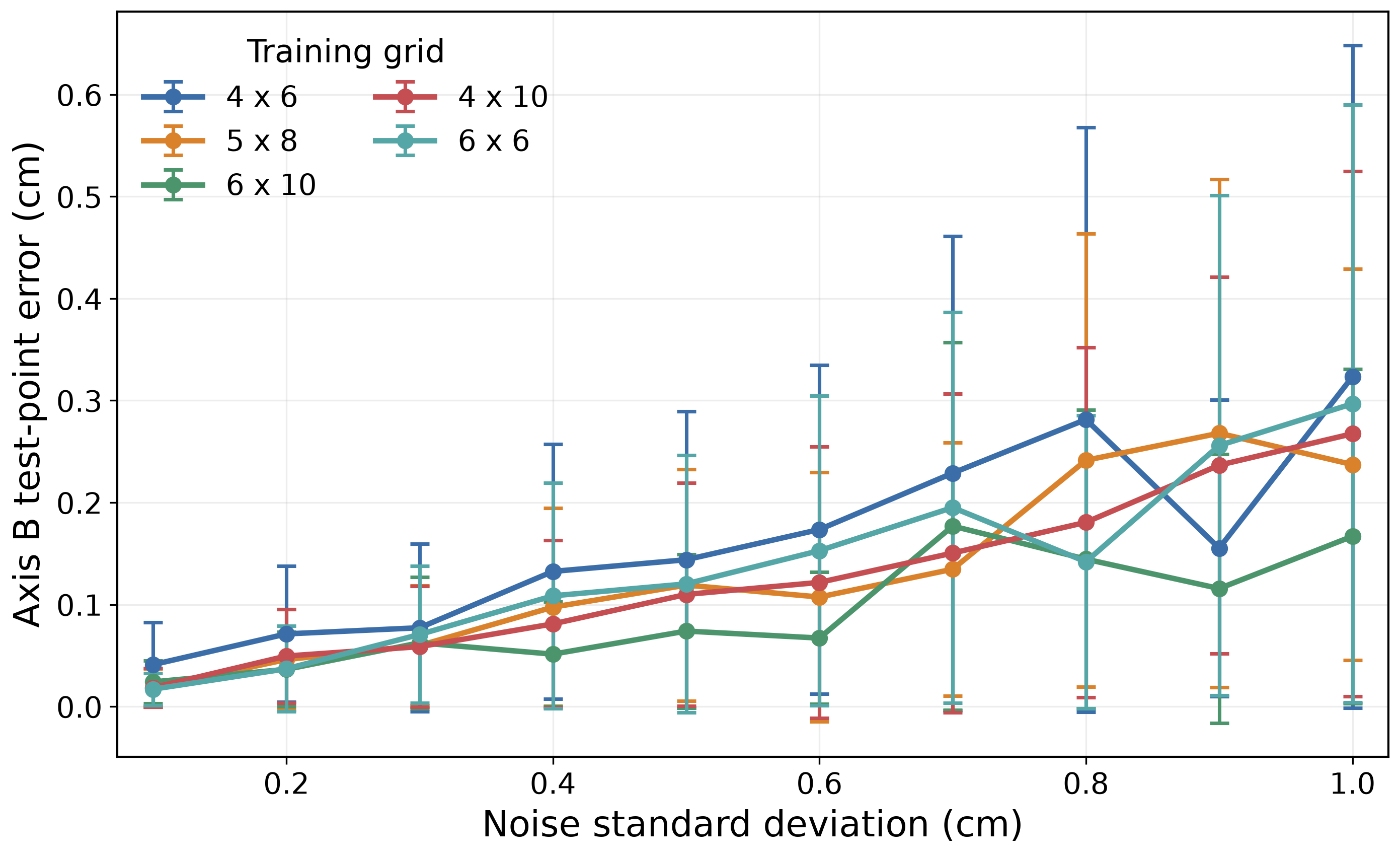}
\caption{Recovery accuracy of the complete second mirror axis in synthetic experiments, evaluated by the test-point error. The error is measured as the distance between corresponding intersections with a perpendicular test plane.}
\label{fig_rescircax}
\end{figure}

\bigskip
In the next computations from here we will
always use the corrected lasers.
In preprocessing step {\bf P4} we compute the second mirror axis $B$, where we copy-pate the (reliable!) recovered $r_B$ is the computation of the axis $B$ itself (\ref{sec_algo}). 
The quality of the recovered axis $B$ is presented in
Figure~\ref{fig_rescircax}.
In synthetic experiments we can evaluate the results
by comparing with the ground truth for $B$. 
To measure the recovery error, we consider the distance between the points of intersection with a perpendicular plane somewhere halfway the workspace. This error measure is natural for our application, because such perpendicular intersection is the only thing we need from $B$ in the algorithm.

The combination $n_1=6$ and $n_2=10$ seems to be a preferable team; 
increasing $n_1$ or $n_2$ yields no significant improvement.

\begin{figure}[h]
\includegraphics[width=\textwidth]{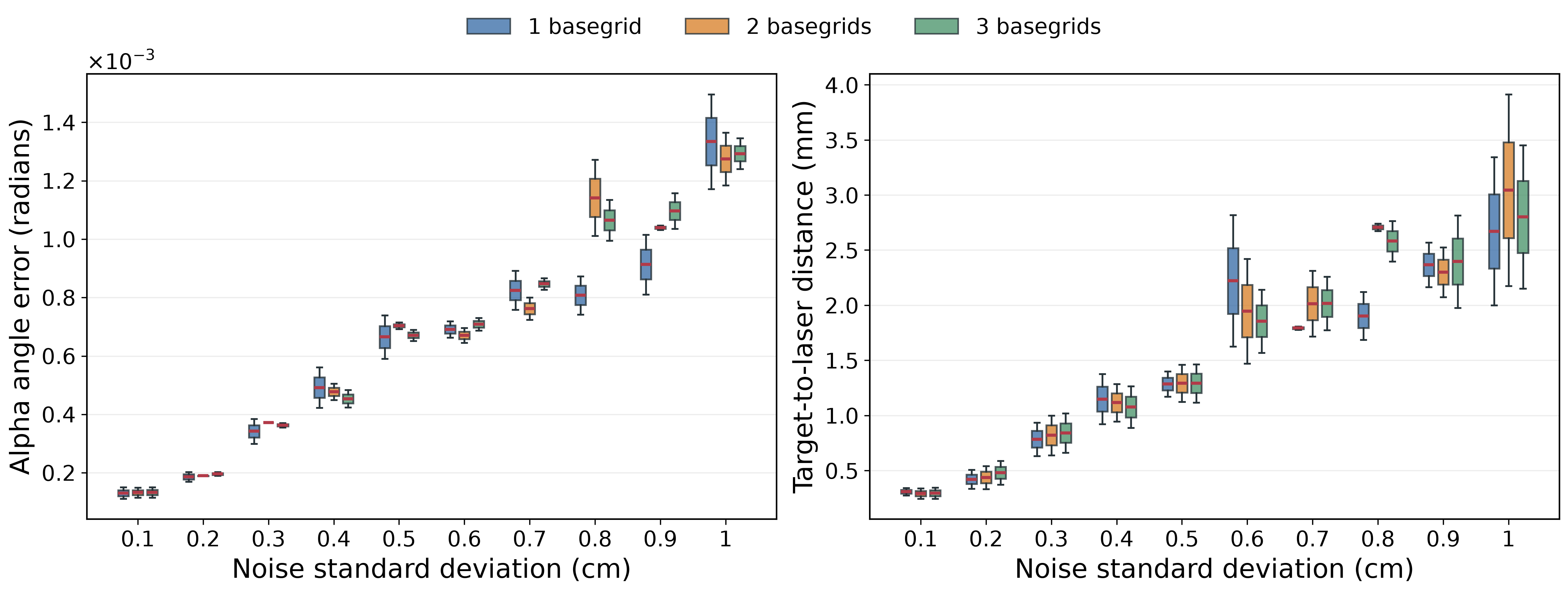}
\caption{Target hitting results in synthetic experiments. The boxplots summarize, over the tested target configurations, the recovered $\alpha$ error and the target-to-laser distance for different noise levels and for one, two, or three selected basegrids. The median is shown by the horizontal line in each box.}
\label{fig_simexp}
\end{figure}

\bigskip
Finally, we report the target hit results of the proposed algorithm in the simulated experiments. Recall that the algorithm first computes the first mirror angle by solving a polynomial equation of degree 4 (Theorem~\ref{th_target}), yielding up to four mathematically correct solutions for $\alpha$. In order to deliver the relevant angle, the algorithm needs an interval of interest or a nearby reference angle. Given the first mirror angle, the second mirror angle is computed to aim the closest hit result. As the computation of $\beta$ compensates the error of the computed $\alpha$ as much as possible, we only take the error for $\alpha$ into account in the evaluation of the recovered mirror angles. In Figure~\ref{fig_simexp} we also present an alternative error measure, being the distance between the query target and the laser line that is associated with the computed angle pair (within the 2M-congruence model).

The results of Figure~\ref{fig_simexp} are obtained for several sizes $n_1\times n_2$
of the measurement data, for several targets at different depths.
As explained in Section~\ref{sec_algo} the algorithm operates in
a most natural way on a basegrid of $3\times 3$ (corrected) lasers. Rather than repeating this computation for many $3\times 3$ subgrids, and delivering $\alpha$ as the mean of all these computations, we suggest to restrict to the (few) best $3\times 3$ subgrid(s) with respect to their performance to predict the other lasers
(Figure~\ref{fig_corvsnon}).
Notice that this 
selection is done during the preprocessing ({\bf P5}). 

\begin{figure}[h]
\includegraphics[width=\textwidth]{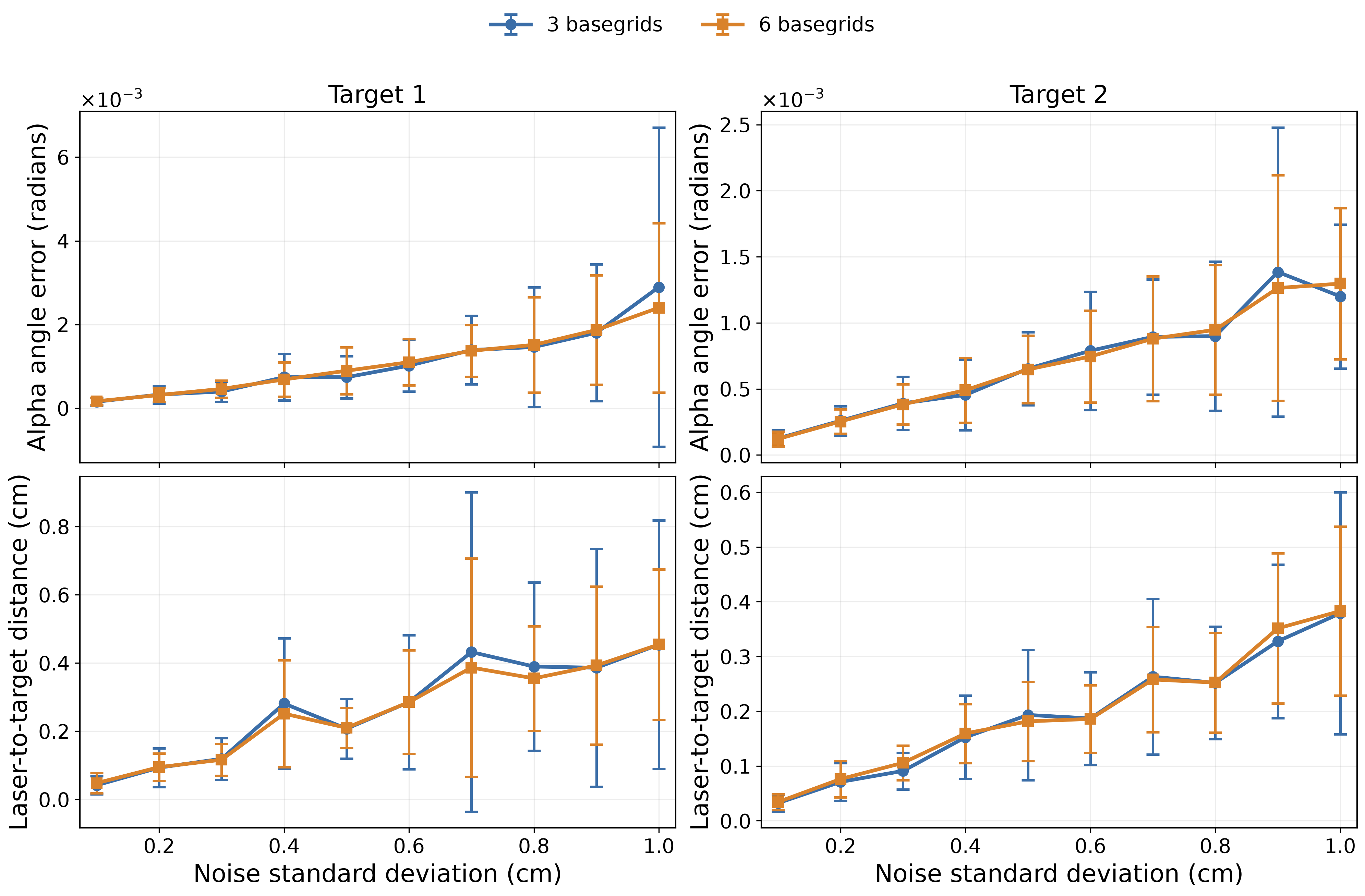}
\caption{Target hitting results in synthetic experiments using the best three versus the best six $3\times3$ basegrids. The comparison shows that using more than the top three basegrids does not substantially improve the recovered $\alpha$-error or the target-to-laser distance.}
\label{fig_top3vs6}
\end{figure}

Figure~\ref{fig_simexp} also compares the results for choosing
three, two or even only one basegrid(s). 
Figure~\ref{fig_top3vs6} shows for the specific case $(n_1,n_2)=(6,10)$ that the target hitting results by means of the best six basegrids are
not significantly more accurate (sometimes even less) than by means of the best three basegrids. Only in the presence of a lot
of measurement noise, using 6 basegrids
is more stable.
This is just an example of the many experiments 
that convinced us that considering more than the top three base grids
is hardly worth the effort.

\subsection{Real experiments}
\label{sec_realexp}

The physical performance of the proposed hitting algorithm has been validated in a lab environment by means of a
Polytec PSV400 Laser Doppler Vibrometer, operating in a workspace with a depth up to 2m. 
We neglect the internal calibration that has been provided by the manufacturer of this GLS. In addition we use a common RGB camera that has been calibrated and transformed to a perfect pinhole camera by means of a Gaussian process by the method decribed in
\cite{GPpinhole}. We did not extrinsically calibrate this camera relative to the vibrometer, but we use the reference frame of the virtual pinhole camera to represent the laser lines and the query targets. The 3D-points that have to be presented always belong to a board equipped with a square grid (Euclidean board), always visible by the camera, enabling us to locate them by the homography method (e.g.\cal\cite{HaZi}). The GLS and the camera have not been moved during the experiments.

The involved vibrometer provides an interface where the user can control the mirror angles $\alpha$ and $\beta$, both with a range of about $20^\circ$. We covered each range with $9$ angles, generating $81$ lasers. A mobile Euclidean board was placed at 14 random positions. In each position it interrupts the 81 outgoing lasers in 81 laserdots. These laserdots are dynamic planar clouds with a diameter up to 5 mm.
Nevertheless, for each fixed position of the whiteboard, they are modeled by 81 coplanar 3D points (laserdot centers). In principle, these data enable us to produce for each of the selected mirror angle pairs $(\alpha,\beta)$ the Pl\"ucker coordinates of the corresponding laser line as the best fit for 14 laserdot centers. 

In order to keep the preprocessing of the algorithm separate from the target queries, we operate on a subset of $n_1=6$ angles for the first mirror and $n_2=7$ angles for the second. Furthermore, the outgoing lasers for these $n_1\cdot n_2=42$ angle pairs are measured by only half of the 14 board positions. The mirror angles that did not participate in these training data yield 6 test lasers, and their intersections with the 7 neglected boards provide unbiased test targets, with the 6 unsuspected angle pairs serving as a reasonable ground truth. 

\bigskip
The simulations in Appendix~\ref{sec_synthexp} demonstrated that the recovery of the direction of the second mirror axis is very reliable using the simple procedure of Section~\ref{sec_3Dtarget} (Lemma~\ref{lemB}). By the lack of a ground truth in the real experiments, the accuracy of this axis direction can be indirectly observed by the positive impact of 
the correction of the measured lasers (using this axis direction) in hitting the target (see further on).

\bigskip
In the simulations we knew the correct angles between the rotating mirrors or, equivalently, the rotating laser line deflections. In the real experiment we have to investigate the reliability of the angle values in the device settings given by the manufacturer. As a matter of fact, we could test this for the complete data set of measurements, not only for the training data. Relying on the accuracy of the recovered direction $r_B$, we can compute the relative rotation angles of the outgoing lasers. We compared them with the angles as provided by the manufacturer by a 2-sided test with 99\% reliability. 

\begin{figure}[h]
\includegraphics[width=\textwidth]{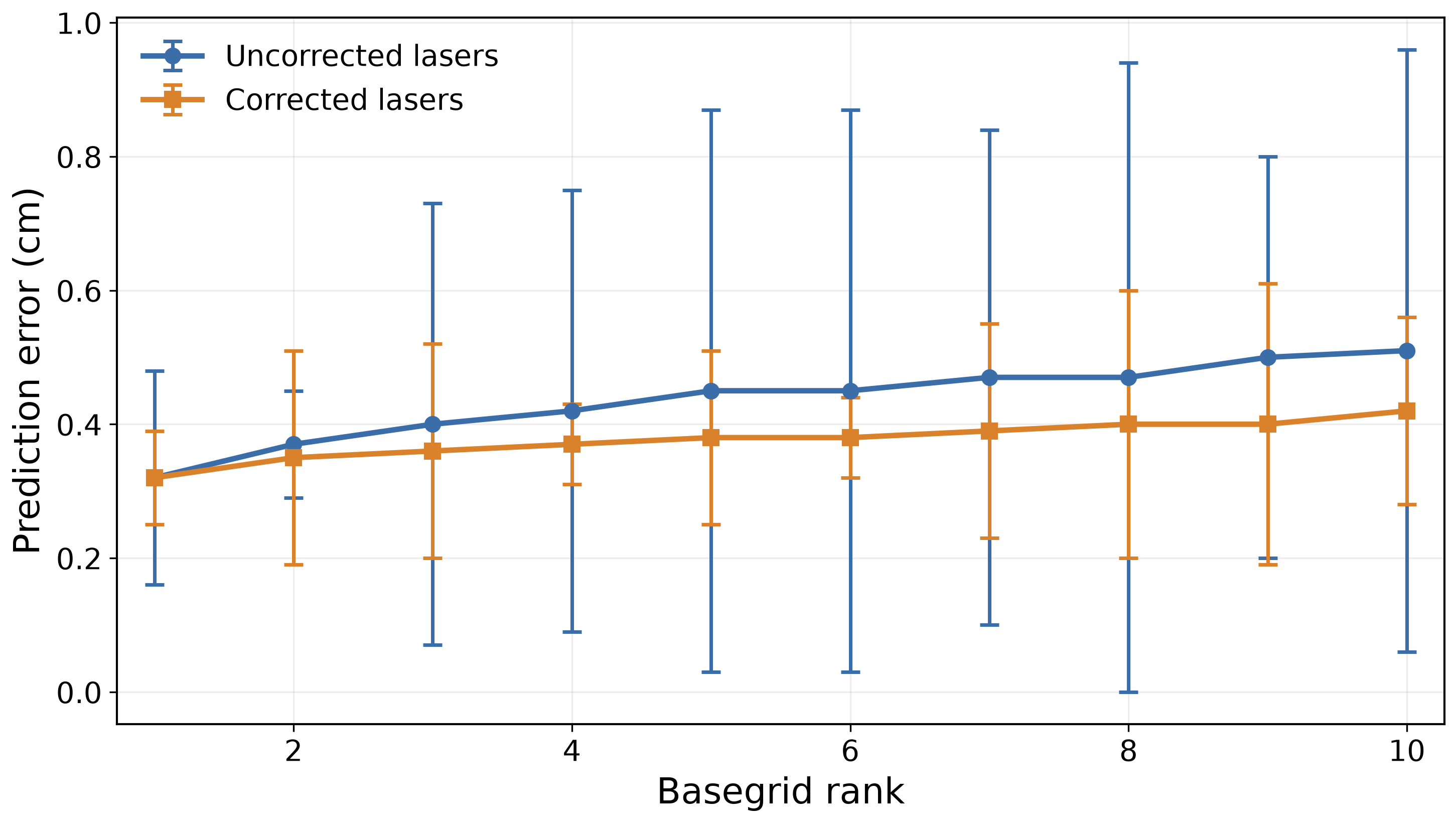}
\caption{Prediction performance of the best $3\times3$ basegrids in the real experiments. Basegrids are ranked by their prediction error, comparing the original laser measurements with the corrected laser measurements.}
\label{fig_tripgen}
\end{figure}

\bigskip
As in Appendix~\ref{sec_synthexp}, we take the opportunity to replace the given training set of lasers by an adapted set with corrected directions.
We expected that the impairments of the physical GLS would make the theoretical 2M-congruence model hard to apply. Nevertheless, as presented in Figure~\ref{fig_tripgen}, the outgoing lasers of a real 
2M-GLS are close to the lines of a 2M-congruence. This was
validated by the prediction of the outgoing test lasers by means of the best
performing $3\times 3$ basegrids (Theorem~\ref{th_gridcalib}). The quality of these predictions is evaluated by the distance between the intersections of a test plane with the (corrected) measured laser and the predicted laser. The test plane is taken perpendicular to the second mirror axis, in the middle of the depth range for possible targets, yielding a relevant error measure between lines for our algorithm.

The the accuracy of the predictions clearly increases if we correct the measurements to be consistent with the direction of axis $B$ and the given angle settings, providing arguments in favor of the recovered axis direction and of the given angle values.

\begin{figure}[h]
\includegraphics[width=\textwidth]{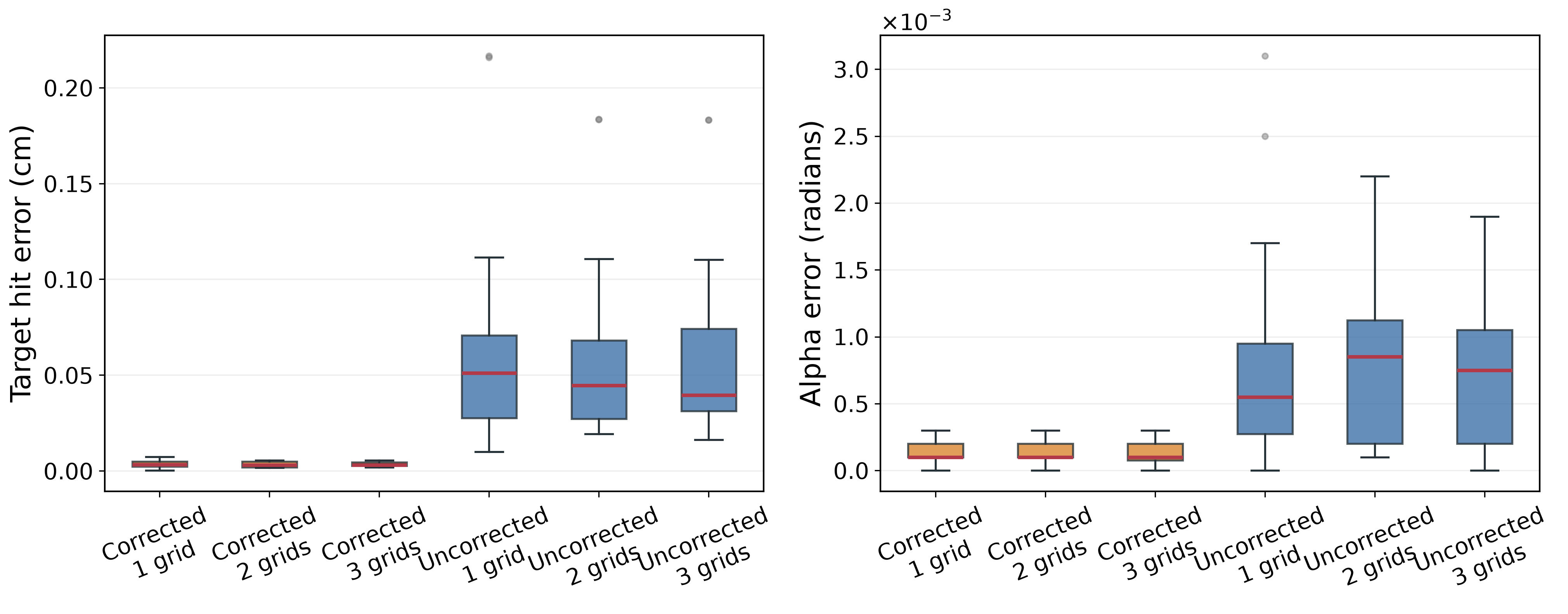}
\caption{Target hitting results in the real experiments. The boxplots compare corrected and uncorrected laser measurements for one, two, and three selected basegrids, reporting the target hit error and the recovered $\alpha$ error. The median is shown by the horizontal line in each box.}
\label{fig_targetscores}
\end{figure}

\bigskip
Finally,  Figure~\ref{fig_targetscores} presents the target hit results of the real experiments, produced by the proposed algorithm combined with the choices suggested by the synthetic experiments. We show the results for several targets (different angle pairs and different board depths), for several numbers of best performing $3\times 3$ basegrids (1 to 3), and with or without correcting the measurement data.

It is logical to measure the hitting error by comparing the computed 
$\alpha$ (first mirror angle) with the first input angle of the
2M-GLS that we used to generate the laser dot that defined the target.
For the same reason as explained in Appendix~\ref{sec_synthexp}, it makes no sense to include the second angle ($\beta$) in the evaluation. 
Alternatively, justified by the results presented in Figure~\ref{fig_tripgen},
we can also use Theorem~\ref{th_gridcalib} to virtually generate the laser that corresponds to the recovered angle pair and use its distance to the target as error measure.

\end{appendices}

\section*{Declarations}

\subsection*{Funding}

\noindent Ivan De Boi is funded by the FWO postdoc fellowship 1217125N.\\
The other authors did not receive support from any organization for the submitted work.

\subsection*{Conflicts of interest/Competing interests}

\noindent 
All authors certify that they have no affiliations with or involvement in any organization or entity with any financial interest or non-financial interest in the subject matter or materials discussed in this manuscript.

\bibliography{mybib}

\end{document}